\documentclass[a4paper,11pt]{article}
\usepackage[T1]{fontenc}
\usepackage{comment,float}
\usepackage[dvipsnames]{xcolor}
\usepackage{jheppub}
\usepackage{array,booktabs,tikz}
\usetikzlibrary{calc,decorations.markings,shapes}

\renewcommand*{\Re}{\mathop{\textsf{Re}}\nolimits}
\renewcommand*{\Im}{\mathop{\textsf{Im}}\nolimits}
\newcommand{\di}{\mathrm{d}}
\newcommand{\order}[1]{O\!\left(#1\right)}
\newcommand{\bmx}{\boldsymbol{x}}
\newcommand{\Mpl}{M_{\text{Pl}}}
\newcommand{\nuc}{*}
\def\pd{\partial}
\newcommand{\g}{{\gamma}}

\newcommand{\planemark}[3][.46]{%
\node[anchor=north east,inner sep=0pt] at #2 {%
\begin{tikzpicture}
\draw[thin] (0,.46)--(0,0)--(#1,0);
\node[anchor=south west,inner sep=0pt,font=\small] at (.04,.07) {$#3$};
\end{tikzpicture}};}

\newcommand{\oj}[1]{}
\newcommand{\af}[1]{}
\newcommand{\vg}[1]{}
\newcommand{\mv}[1]{}

\title{\boldmath Towards bra-ket wormholes for inflation}
\author[\protect\ensuremath{\langle\psi|}]{Alessandro Fumagalli,}
\author[\protect\ensuremath{|\psi\rangle}]{Victor Gorbenko,}
\author[\protect\ensuremath{\langle\chi|\psi\rangle}]{Oliver Janssen,}
\author[\protect\ensuremath{|\psi\rangle}]{Mattia Varrone}

\affiliation[\protect\ensuremath{\langle\psi|}]{ITFA and GRAPPA, University of Amsterdam, 1090 Amsterdam, The Netherlands
}

\affiliation[\protect\ensuremath{|\psi\rangle}]{
Laboratory for Theoretical Fundamental Physics, EPFL, 1015 Lausanne, Switzerland
}

\affiliation[\protect\ensuremath{\langle \chi|}]{
Institute for Theoretical Physics and Leuven Gravity Institute, KU Leuven, 3001 Leuven, Belgium
}
\emailAdd{a.fumagalli@uva.nl}
\emailAdd{victor.gorbenko@epfl.ch}
\emailAdd{oliver.janssen@kuleuven.be}
\emailAdd{mattia.varrone@epfl.ch}
\abstract{Bra-ket wormholes are smooth spacetime geometries that connect the bra and the ket of the wave function of the universe. We explore whether such geometries can give a dominant contribution to the state of the universe at the beginning of inflation. The construction includes a pre-inflationary phase dominated by a fluid with an appropriate equation of state so that it can support such a wormhole. We study several models in which matter is realized by a scalar field. Depending on the kinetic term, potential and the integration contour for the metric, some of the models provide a large contribution which is enhanced by both the volume and Hubble scale. We also discuss various stability criteria of our solutions with respect to the short wavelength perturbations.}

\begin{document}
\maketitle
\flushbottom
\begingroup\allowdisplaybreaks

\section{Introduction}
One of the outstanding problems in theoretical cosmology is to determine how the initial conditions for the evolution of our Universe arose. An appealing proposal \cite{Hartle:1983ai} uses the gravitational path integral to define a wave function
\begin{align} \label{eq:HHproposal}
    \Psi[h_{ij},\phi_b] = \overset{h_{ij},\phi_b}{\int} \mathcal{D} g_{\mu \nu} \mathcal{D} \phi \, e^{iS[g_{\mu \nu}, \phi]} \,,
\end{align}
where $h_{ij}$ and $\phi_b$ are the induced metric and field configuration on a Cauchy surface, and the lower integration boundary is specified by summing over all possible (complexified) geometries that have no other boundary. This wave function in principle describes the state of all degrees of freedom in the universe and its square gives a probability distribution for the metric and fields on the Cauchy surface. For now we keep explicit the metric and a single scalar field and other arguments of the wave function are suppressed. A more general object that can be studied is a density matrix
\begin{align} \label{eq:densitymatrixpathintegral}
    \varrho[h_{ij}^{K},h_{ij}^{B};\phi_b] = \overset{h_{ij}^K,\phi_b}{\underset{h_{ij}^B,\phi_b}{\int}} \mathcal{D} g_{\mu \nu} \mathcal{D} \phi \, e^{iS[g_{\mu \nu}, \phi]} \,.
\end{align}
Here $\phi$ is used as a clock, so it is kept the same on the bra and ket sides. In an inflationary setup, one option is to take the final boundary to be the reheating surface. Then the scalar can be the inflaton, with $\phi_b = \phi_r$ its value at the end of inflation. If the quantum states \eqref{eq:HHproposal} or \eqref{eq:densitymatrixpathintegral} describe classical universes, the metric and field should tend to the real, approximately de Sitter evolution in the region leading to the boundary~\cite{Hartle:2008ng}. When we compute diagonal elements to extract a probability distribution, the approximately Lorentzian evolution cancels between the bra and the ket. The probability distribution then depends on the field values at reheating through quantities at the surface where the geometry transitions from Euclidean (or complex) to Lorentzian, which we refer to as the nucleation surface.
It is also natural to take a partial trace over some of the degrees of freedom. For example we will often trace over the short-distance modes of the fields since we do not directly observe them.

An equivalent procedure is to construct a Euclidean (or complex) geometry with a compact time direction, cut it open at a surface that admits a Lorentzian continuation, and fix the boundary conditions there. This produces the same density matrix \eqref{eq:densitymatrixpathintegral}. One can then glue Lorentzian cosmologies to these cuts. The action of the cut-open instanton provides a probability distribution for the initial conditions of the semiclassical cosmology. In an inflationary context these are then initial conditions for inflation.

\begin{figure}[htbp]
\centering
\definecolor{nucleationViolet}{HTML}{685783}
\definecolor{nucleationTeal}{HTML}{197574}
\begin{tikzpicture}[
    x=1.12cm,y=1.12cm,line cap=round,line join=round,
    complex rim/.style={draw=nucleationViolet,line width=.8pt},
    bra sheet/.style={draw=nucleationTeal,fill=nucleationTeal!8,line width=.75pt},
    ket sheet/.style={bra sheet,fill=nucleationTeal!19},
    hidden edge/.style={draw=nucleationTeal!85,line width=.65pt,
        dash pattern=on 2pt off 1.8pt},
    branch label/.style={font=\footnotesize,text=nucleationTeal!80!black,
        anchor=west,inner sep=2pt},
    seam label/.style={font=\footnotesize,text=black!80,align=right,
        anchor=east,inner sep=2pt},
    panel label/.style={font=\small,anchor=north}
]

    \begin{scope}
        \coordinate (hhKetLeft) at (124:1.14);
        \coordinate (hhKetRight) at (292:1.14);
        \coordinate (hhBraLeft) at (112:1.14);
        \coordinate (hhBraRight) at (304:1.14);
        \fill[nucleationViolet!15] (0,0) circle[radius=1.14];
        \fill[white] (hhKetLeft) arc[start angle=124,end angle=112,radius=1.14]
            -- (hhBraRight) arc[start angle=304,end angle=292,radius=1.14] -- cycle;
        \draw[complex rim] (hhKetLeft) arc[start angle=124,end angle=292,radius=1.14]
            (hhBraRight) arc[start angle=304,end angle=472,radius=1.14];

        \coordinate (hhBraTopLeft) at (-1.09,2.76);
        \coordinate (hhBraTopRight) at (1.43,2.02);
        \coordinate (hhKetTopLeft) at (-1.34,2.52);
        \coordinate (hhKetTopRight) at (1.18,1.77);
        \path[bra sheet] (hhBraLeft) -- (hhBraRight)
            .. controls (0.77,-0.07) and (0.96,1.60) .. (hhBraTopRight)
            .. controls (0.56,2.06) and (-0.22,2.42) .. (hhBraTopLeft)
            .. controls (-0.64,2.20) and (-0.41,1.62) .. (hhBraLeft) -- cycle;
        \path[ket sheet] (hhKetLeft) -- (hhKetRight)
            .. controls (0.56,-0.13) and (0.72,1.36) .. (hhKetTopRight)
            .. controls (0.30,1.85) and (-0.49,2.22) .. (hhKetTopLeft)
            .. controls (-0.86,1.95) and (-0.65,1.48) .. (hhKetLeft) -- cycle;
        \draw[hidden edge] (hhBraTopLeft)
            .. controls (-0.64,2.20) and (-0.41,1.62) .. (hhBraLeft);
        \node[branch label] at (hhBraTopRight) {ket};
        \node[branch label] at (1.43,1.77) {bra};

        \coordinate (hhSeam) at ($(hhKetLeft)!.61!(hhKetRight)$);
        \node[seam label] (hhData) at (-1.38,-0.38)
            {Nucleation\\$(h_{ij,\nuc},H_*)$};
        \draw[black!60,thin] (hhData.east) -- (-1.06,-0.38) -- (hhSeam);
        \fill[black!70] (hhSeam) circle[radius=1.1pt];
        \node[panel label] at (0,-1.66) {(a) Hartle--Hawking};
    \end{scope}

    \begin{scope}[shift={(5.35,0)}]
        \coordinate (whKetOuter) at (143:1.40);
        \coordinate (whKetInner) at (143:.60);
        \coordinate (whBraOuter) at (134:1.40);
        \coordinate (whBraInner) at (134:.60);
        \fill[nucleationViolet!15,even odd rule]
            (0,0) circle[radius=1.40] (0,0) circle[radius=.60];
        \fill[white] (whKetOuter) arc[start angle=143,end angle=134,radius=1.40]
            -- (whBraInner) arc[start angle=134,end angle=143,radius=.60] -- cycle;
        \draw[complex rim] (whKetOuter) arc[start angle=143,end angle=494,radius=1.40]
            (whKetInner) arc[start angle=143,end angle=494,radius=.60];

        \coordinate (whBraTopLeft) at (-1.37,2.76);
        \coordinate (whBraTopRight) at (0.68,2.02);
        \coordinate (whKetTopLeft) at (-1.57,2.52);
        \coordinate (whKetTopRight) at (0.41,1.77);
        \path[bra sheet] (whBraOuter) -- (whBraInner)
            .. controls (-0.35,0.99) and (-0.11,1.72) .. (whBraTopRight)
            .. controls (0.05,2.18) and (-0.62,2.63) .. (whBraTopLeft)
            .. controls (-1.11,2.25) and (-0.92,1.55) .. (whBraOuter) -- cycle;
        \path[ket sheet] (whKetOuter) -- (whKetInner)
            .. controls (-0.53,1.00) and (-0.26,1.61) .. (whKetTopRight)
            .. controls (-0.18,1.94) and (-0.84,2.38) .. (whKetTopLeft)
            .. controls (-1.35,1.98) and (-1.06,1.40) .. (whKetOuter) -- cycle;
        \draw[hidden edge] (whBraTopLeft)
            .. controls (-1.11,2.25) and (-0.92,1.55) .. (whBraOuter);
        \node[branch label] at (whBraTopRight) {ket};
        \node[branch label] at (whKetTopRight) {bra};

        \coordinate (whSeam) at ($(whKetOuter)!.53!(whKetInner)$);
        \node[seam label] (whData) at (-1.53,0.21)
            {Nucleation\\$(h_{ij,\nuc},H_*)$};
        \draw[black!60,thin] (whData.east) -- (-1.20,0.21) -- (whSeam);
        \fill[black!70] (whSeam) circle[radius=1.1pt];
        \node[panel label] at (0,-1.66) {(b) Bra-ket wormhole};
    \end{scope}
\end{tikzpicture}
\caption{The compact instanton picture for the Hartle--Hawking saddle and the bra-ket wormhole. The Euclidean or complex geometry (purple) is cut at the Hartle--Hawking equator or along a spatial slice of the wormhole. The Lorentzian bra and ket branches (green) attach at the nucleation surface, where one can specify the induced metric $h_{ij,\nuc}$ on each branch and the Hubble value at the beginning of inflation $H_*$. For the Hartle--Hawking saddle $h_{ij,\nuc}$ and $H_*$ are directly related, while for the bra-ket wormhole their relation is model-dependent. In particular, they can be independent.}
\label{fig:nucleation_surfaces}
\end{figure}
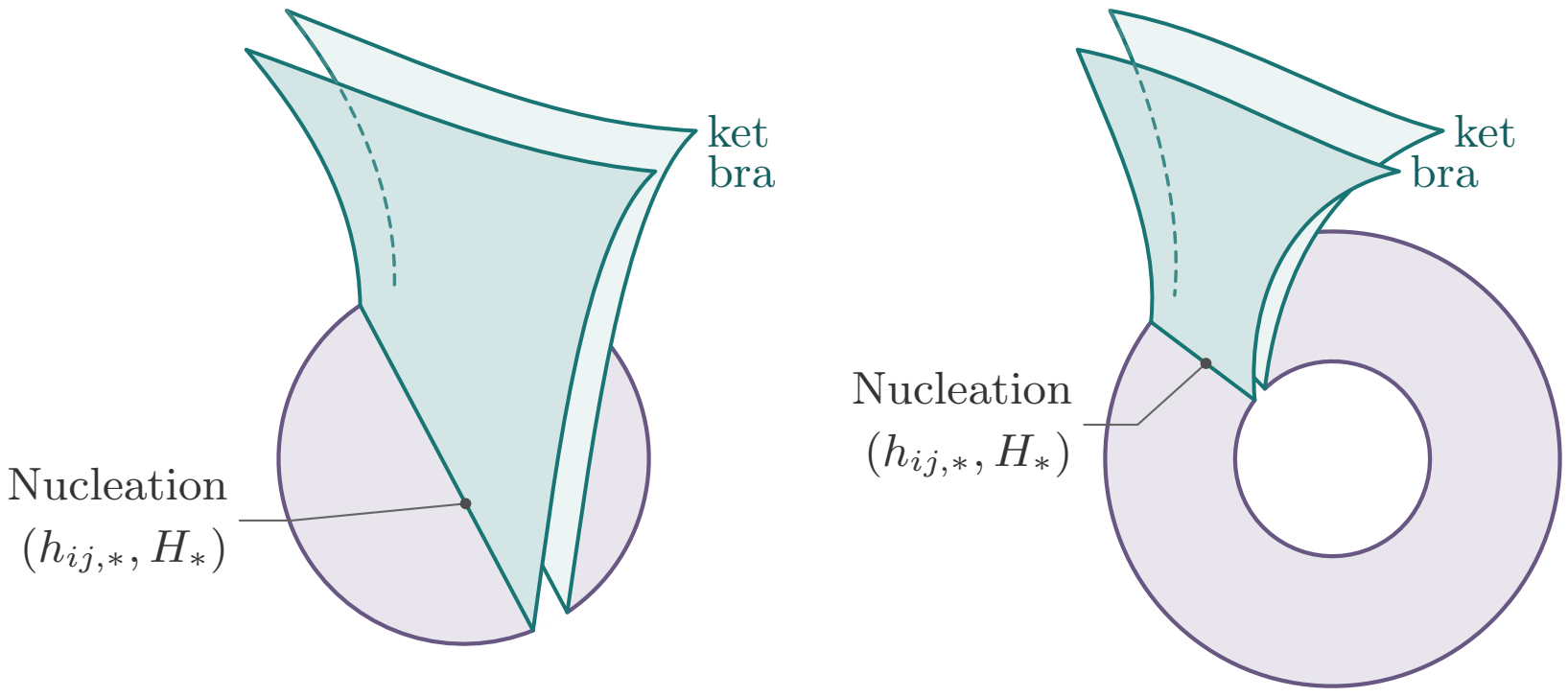

The simplest semiclassical saddle, which we refer to as the Hartle--Hawking (HH) state, consists of an approximate half four-sphere glued to an approximate expanding de Sitter region. In the compact instanton picture described above, we can think of it as a sphere that we cut open and glue to expanding inflationary cosmologies, as in Fig.~\ref{fig:nucleation_surfaces}. Evaluating the diagonal density matrix (or the wave function squared) gives
\begin{align} \label{eq:hhdensitymatrix}
\varrho[h_{ij,*},h_{ij,*};\phi_*] = |\Psi[h_{ij,*},\phi_*]|^2 \approx \exp\!\left( \frac{8 \pi^2 \Mpl^2}{H_*^2} \right) = \exp\!\left[ (\Mpl H_*)^2 V_4 \right] \,,
\end{align}
where $H_* = H(\phi_*)$ is the de Sitter scale set by the inflaton potential at the nucleation value and $V_4(h_{ij,*},\phi_*)$ is proportional to the four-volume of the complex instanton, which in this case is $H_*^{-4}$. This distribution favors small $H_*$ and hence inflation that starts at low inflaton potential energy and lasts for very few e-folds, as reviewed recently in~\cite{Maldacena:2024uhs}.

Various solutions to this problem have been discussed \cite{Vilenkin:1986cy,Hartle:2007gi,Maldacena:2024uhs,Ivo:2024ill,Godet:2026gqw}. In particular, it has been pointed out \cite{Page:1986vw,Barvinsky:2006uh,Penington:2019kki,Chen:2020tes,Anous:2020lka} that the density matrix \eqref{eq:densitymatrixpathintegral} can receive additional contributions from bra-ket wormholes, which connect the bra and the ket and could resolve this issue with the HH state. Explicit on-shell solutions have been constructed in two- and three-dimensional toy models \cite{Fumagalli:2024msi,Blommaert:2025rgw,Blommaert:2026jrh}.

In this work, we construct solutions of this type in four-dimensional cosmological models. We mainly consider models in which the spatial slices have the topology of a three-torus. This is motivated by the fact that we would like to be able to make the universe large and approximately flat already at the nucleation surface and thus curvature can be small. We describe solutions within an effective theory that consists of Einstein gravity with a positive cosmological constant, which fixes the Hubble constant $H_*$, and an additional matter sector that dominates the universe ``before inflation'' and supports the wormhole throat. The bra-ket wormhole geometry avoids the singularity that this fluid-dominated epoch has at early Lorentzian times, as depicted in Fig.~\ref{fig:lorentzian_epochs}. In this work we keep the cosmological constant fixed but it can later be promoted to an inflationary potential. We show that generically the weighting of the density matrix is of the form
\begin{align}
    \varrho \approx \exp\!\left( \mathfrak{c} \Mpl^2 H_*^2 \times H_*^{-1} a_*^3 \right) \,,
\end{align}
since now the four-volume of the complex region is $H_*^{-1} a_*^3$, where $a_*^3=\text{vol}(h_{ij,*})$ is the spatial volume of the torus at nucleation, and $\mathfrak{c}$ is a numerical constant whose sign and magnitude depend on the model. Unlike in the HH case, the three-volume does not directly depend on $H_*$, and some independent mechanism may either fix it or let it vary freely. The resulting probability distribution gives a weighting for both parameters, which opens the possibility of having a large exponent which grows with $H_*$ and $a_*$, so it may prefer both large volume and long inflation.

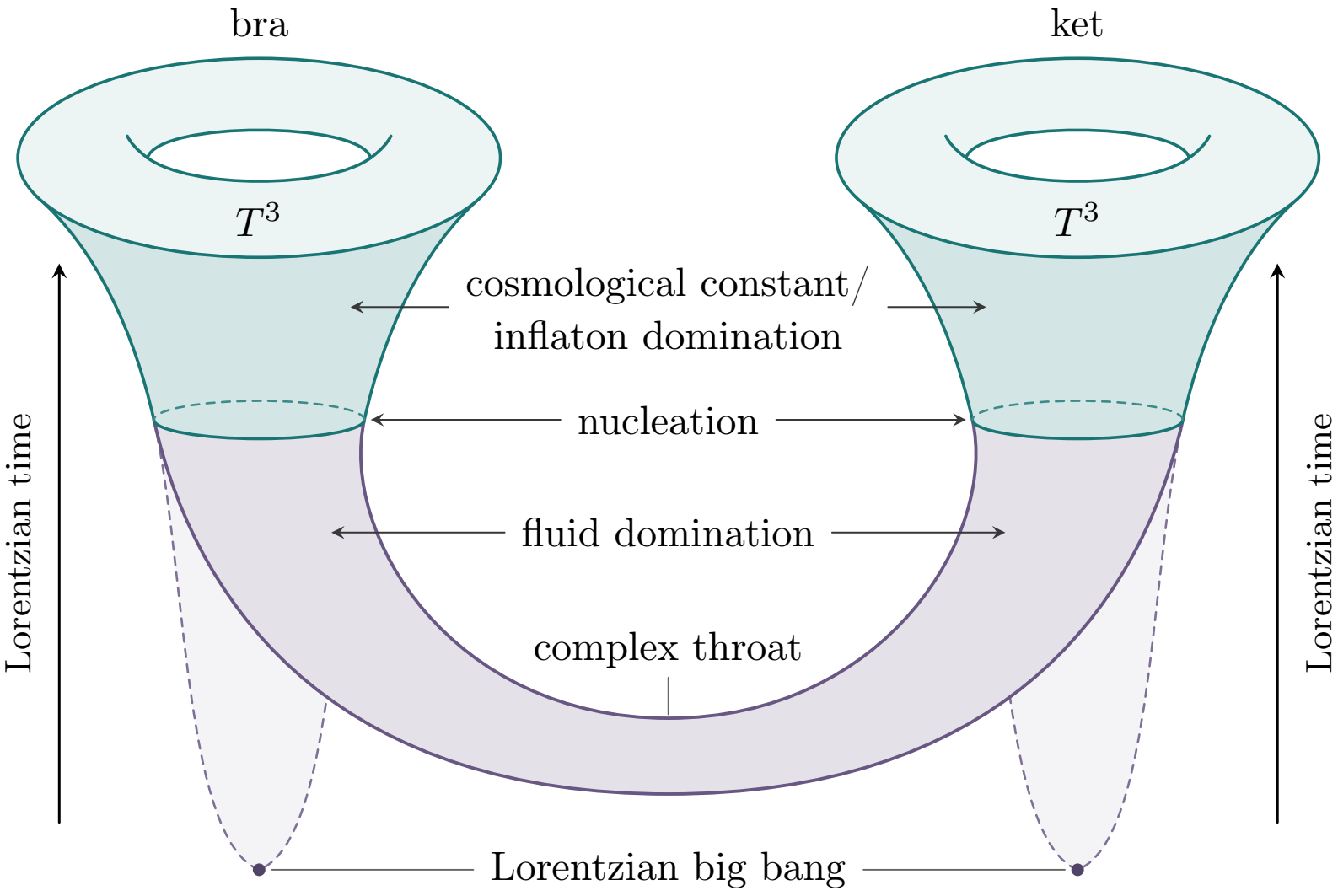
\begin{figure}[htbp]
\centering
\resizebox{.70\linewidth}{!}{\begin{tikzpicture}[
    x=.92cm,y=.82cm,line cap=round,line join=round,>=stealth,
    every node/.style={inner sep=1pt,text=black,font=\normalfont\small},
    rim/.style={line width=.75pt},
    guide/.style={line width=.4pt,draw=black!60},
    pointer/.style={draw=black!78,line width=.42pt,->,shorten <=3pt},
    hidden/.style={line width=.55pt,dash pattern=on 2pt off 1.8pt},
    time arrow/.style={draw=black,line width=.62pt,->}
  ]
  \definecolor{sea}{HTML}{197574}
  \definecolor{iris}{HTML}{685783}
  \def\arm{3.85}

  \foreach \side in {-1,1}{
    \begin{scope}[shift={(\side*\arm,0)}]
      \path[draw=iris!85,fill=iris!7,hidden]
        (-.99,4.37) .. controls (-.68,2.82) and (-.72,-.06) .. (0,-.38)
        .. controls (.72,-.06) and (.68,2.82) .. (.99,4.37);
      \fill[iris!78!black] (0,-.38) circle (1.55pt);
    \end{scope}
  }

  \path[draw=iris,fill=iris!18,line width=.8pt]
    (-4.84,4.37)
    .. controls (-4.41,2.22) and (-2.99,.42) .. (0,.42)
    .. controls (2.99,.42) and (4.41,2.22) .. (4.84,4.37)
    -- (2.86,4.37)
    .. controls (3.10,3.17) and (2.05,1.22) .. (0,1.22)
    .. controls (-2.05,1.22) and (-3.10,3.17) .. (-2.86,4.37) -- cycle;

  \foreach \side/\state in {-1/bra,1/ket}{
    \begin{scope}[shift={(\side*\arm,0)}]
      \path[draw=sea,fill=sea!19,rim]
        (-.99,4.37) .. controls (-1.17,5.27) and (-1.52,6.17) .. (-2.095,6.73)
        -- (2.095,6.73) .. controls (1.52,6.17) and (1.17,5.27) .. (.99,4.37)
        arc[start angle=0,end angle=-180,x radius=.99,y radius=.20] -- cycle;
      \draw[sea!85,hidden] (.99,4.37)
        arc[start angle=0,end angle=180,x radius=.99,y radius=.20];
      \begin{scope}[shift={(0,7.135)}]
        \path[draw=sea,fill=sea!8,rim] (0,0) ellipse[x radius=2.27,y radius=1.05];
        \path[draw=sea,fill=white,rim]
          (-1.05,0) .. controls (-.95,.39) and (.95,.39) .. (1.05,0)
          .. controls (.65,-.33) and (-.65,-.33) .. (-1.05,0);
        \foreach \s in {-1,1}{
          \draw[sea,rim] (\s*1.05,0) .. controls (\s*1.15,.083) and (\s*1.21,.16) .. (\s*1.24,.23);
        }
        \node at (0,-.65) {$T^3$};
        \node at (0,1.43) {\state};
      \end{scope}
    \end{scope}
    \draw[time arrow] (\side*5.73,.12) -- (\side*5.73,6.02);
    \node[rotate=90,font=\normalfont\footnotesize] at (\side*6.12,3.07) {Lorentzian time};
  }

  \node[align=center] (vacuum) at (0,5.56)
    {cosmological constant/\\inflaton domination};
  \node (equality) at (0,4.37) {nucleation};
  \node (fluid) at (0,3.18) {fluid domination};
  \foreach \side/\anchor in {-1/west,1/east}{
    \draw[pointer] (vacuum.\anchor) -- (\side*2.99,5.56);
    \draw[pointer] (equality.\anchor) -- (\side*2.80,4.37);
    \draw[pointer] (fluid.\anchor) -- (\side*3.17,3.18);
  }
  \node at (0,1.94) {complex throat};
  \draw[guide] (0,1.65) -- (0,1.26);
  \node (crunch) at (0,-.38) {Lorentzian big bang};
  \draw[guide] (-3.73,-.38) -- ([xshift=-3pt]crunch.west)
                 (3.73,-.38) -- ([xshift=3pt]crunch.east);
\end{tikzpicture}}
\caption{Schematic geometry of a bra-ket wormhole with $T^3$ spatial slices. The dashed curves show how each universe would feature a big-bang if we followed it backwards in Lorentzian time. The complex throat (violet) avoids the singularity and joins the bra and ket near the transition from fluid to vacuum domination.}
\label{fig:lorentzian_epochs}
\end{figure}

Whether or not these bra-ket wormhole solutions resolve the phenomenological problems of the HH state, they are of interest as contributions to the path integral, much like the ones introduced to study features of black holes~\cite{Penington:2019npb,Almheiri:2019psf,Penington:2019kki,Almheiri:2019qdq,Almheiri:2020cfm,Saad:2018bqo,Chen:2023hra}, and possible duals to de Sitter space~\cite{Yang:2025lme}. In 2D bra-ket wormholes also resolve the entanglement entropy puzzles discussed in~\cite{Chen:2020tes,Fumagalli:2024msi} and hence they may also give an insight into the meaning of the de Sitter entropy in four dimensions.

Whether the density matrices in our models favor larger or smaller values of the Hubble parameter at the beginning of inflation depends on the sign of the parameter $\mathfrak{c}$. We start by discussing a generic class of models of wormholes with toroidal spatial slices, supported by a fluid that is described microscopically by a $P(X)$ theory, with $X = -(\partial \chi)^2/2$. The first model, a monomial $P(X) = X^n$, realizes perfect fluids with a constant speed of sound and equation-of-state parameter $w \in [0,1]$. These include dust, radiation and a stiff scalar equivalent to an axion. In these models, $\mathfrak{c} < 0$, and the preference for small $H_*$ and small universes presents a problem similar to that of the HH state. Moreover, the negative exponent makes this contribution subleading to the HH contribution. We nevertheless examine the small universes favored by the $\mathfrak{c} < 0$ model. At sufficiently small nucleation volumes, the Casimir energy of additional matter fields on the torus can dominate the energy balance in the Friedmann equation. We therefore also consider wormholes supported by the negative Casimir energy of a conformal field theory (CFT). The CFT partition function and the classical gravitational action contribute to the exponent with the same scaling, giving
\begin{align}
    \varrho \approx \exp\!\left( \mathfrak{c}_{\text{cft}} \sqrt{\frac{\Mpl}{H_*}} \right) \,,
\end{align}
where $\mathfrak{c}_{\text{cft}}$ is a numerical constant dependent on the CFT. This distribution has a positive exponent but is parametrically smaller than the HH one, and also favors small $H_*$.

We then consider matter described by the Dirac--Born--Infeld (DBI) action~\cite{Bilic:2001cg,Silverstein:2003hf,Alishahiha:2004eh,Chen:2006nt}, which also falls in the $P(X)$ class. For this model, one finds $\mathfrak{c} = 0$. The weight is thus dominated by the one-loop contribution which we model by a thermal contribution of conformal fields. The physical inverse temperature at nucleation is $\beta_{\text{phys}}  \sim H_*^{-1}$. The CFT thermal partition function in the regime $\beta_{\text{phys}} \ll a_*$ comes from the Casimir term in the other channel and gives a positive contribution of the form
\begin{align}
    \varrho \approx \exp\!\left[ \mathfrak{c}_{\text{th}}(H_* a_*)^3 \right] \,,
\end{align}
where $\mathfrak{c}_{\text{th}} > 0$. This distribution also favors the nucleation of a large universe ($a_\nuc$ large) in a large-$H_*$ vacuum. 

We then look for a model where the enhancement comes from the classical action. We find that this is possible for a conformally coupled scalar with a quartic interaction, for some values of the coupling.

We also discuss the stability of these solutions in the presence of probe matter fields described by a CFT, or by a heavy scalar field. These are a proxy for good UV behavior of a generic perturbation around these backgrounds, which we require our solutions to satisfy. Our main goal is to avoid fast, especially ghost-like, instabilities. We show that these criteria rule out some solutions, for example the four-dimensional uplift of the de Sitter Jackiw-Teitelboim solution of \cite{Fumagalli:2024msi}. 

In this paper we do not consider slow instabilities, which we refer to as ``IR'', and we do not consider the probability distribution for non-zero modes that are superhorizon at the nucleation surface. In fact, most of our models do not provide a well-defined distribution for such modes. One way to interpret our solutions is then to demand that $a_*<H_*^{-1}$.  This removes the problematic modes but also removes the interesting possibility of realizing a large universe at nucleation and dominating over the HH contribution to the path integral. Nevertheless, it appears that IR instabilities are model-dependent and can be removed by minor modifications, and thus we believe that the models we present here are a good starting point for building phenomenologically relevant bra-ket wormhole models.

We leave several technical details to the appendices, in which we also discuss axion bra-ket wormholes with three-sphere slices, the relation of our stability criteria to the Kontsevich--Segal--Witten (KSW) criterion~\cite{Kontsevich:2021dmb,Witten:2021nzp}, and an interpretation of our solutions in the language of canonical quantization. We conclude with a discussion of the results and future directions.

\section{Generic construction with a fluid}
We start by discussing a generic construction of bra-ket wormholes supported by a fluid that is present in a pre-inflationary epoch. We show how to connect the Lorentzian bra and ket branches along a contour in the complex time plane that avoids the Big Bang singularity, and study the stability of probe fields on the resulting geometry. The contribution of such bra-ket wormholes to the density matrix of the universe depends on the microscopic realization of the fluid. A collection of models will be studied in \S\ref{sec:models_and_actions}.

\subsection{Background geometry and contour}\label{sec:generic_fluid}
We consider Friedmann--Lema\^itre--Robertson--Walker (FLRW) backgrounds with flat $T^3$ spatial slices,\footnote{A model with spatial curvature is discussed in Appendix~\ref{sec:sphere_wormhole}.}
\begin{align} \label{eq:FLRWflat}
    \di s^2 = -\di t^2 + a(t)^2 \di x_i \di x^i \,, \quad
    x_i \sim x_i + 1 \,.
\end{align}
The system is described by Einstein gravity with positive vacuum energy $V_*$ and matter Lagrangian $\mathcal{L}_{\text{fluid}}$:
\begin{align} \label{eq:fluid_bulk_action}
    S_{\text{bulk}} = \int \di^4 x \sqrt{-g} \left( \frac{\Mpl^2}{2} R - V_* + \mathcal{L}_{\text{fluid}} \right) \,.
\end{align}
We denote the constant $V_*$ this way to emphasize that in an inflationary scenario it will be replaced by the value of the inflaton potential at the nucleation surface $V(\phi_*)$. We first consider fluids with a constant equation of state $p = w \rho$ with $w > -1$. Stress-tensor conservation gives the evolution of the energy density
\begin{align} \label{eq:fluid_density_scaling}
    \dot{\rho} + 3 \frac{\dot{a}}{a}(\rho + p) = 0 \quad \Rightarrow \quad
    \rho = \rho_* \, a^{-3(1+w)} \,,
\end{align}
in terms of a reference density $\rho_*$, fixed by the microscopic boundary data. The Hamiltonian constraint then reads
\begin{align} \label{eq:friedmann_fluid}
    3 H^2 \Mpl^2 = V_* + \rho_* \, a^{-3(1+w)} \,,
\end{align}
where $H = \dot{a}/a$ is the Hubble parameter. We write the solution as
\begin{align} \label{eq:scale_factor_gen}
    a(t) = a_* \sinh^\alpha(-H_* t/\alpha) \,,
\end{align}
where
\begin{align} \label{eq:fluid_scales}
    H_*^2 = \frac{V_*}{3 \Mpl^2} \,, \quad
    a_* = \left( \frac{\rho_*}{V_*} \right)^{\alpha/2} \,, \quad
    \alpha = \frac{2}{3(1 + w)} \,.
\end{align}
We have chosen the origin of time so that one of the Big Bang singularities occurs at $t=0$, and the direction of time so that a real contracting cosmology lies on the negative real axis, where $a(t) \sim e^{H_*|t|}$ for $t \ll -\alpha/H_*$. Since the metric is periodic in the imaginary time direction, there are infinitely many copies of cosmologies on a single $t$-plane. When $a = a_*$, which happens when $t = O(-\alpha/H_*)$, the fluid energy density equals $V_*$.

We continue $t$ into the complex plane and study geometries connecting the Lorentzian cosmologies associated with the bra and ket. These lie on the lines $\Im t = \pm \pi \alpha/H_*$ with $\Re t > 0$. We will use the scale factor as a clock and impose equal boundary sizes, $a_K = a_B = \ell$, at the bra and ket endpoints. A natural first example is the \emph{$U$-contour} shown in Fig.~\ref{fig:u_contour_fluid}, which passes to the left of $t = 0$ and joins the complex conjugate endpoints $t_{B,K} = t_c \pm i \pi \alpha/H_*$.\footnote{The $U$-contour is essentially the $2\pi$-contour in the terminology of \cite{Chen:2020tes}. We do not call it $2\pi$ because temperature happens to be different. It is natural to ask whether there is a more minimal contour, an analog of the $\pi$ contour emphasized in \cite{Chen:2020tes} and \cite{Fumagalli:2024msi}. While such a contour exists in some of our models, it has some unpleasant properties because the scale factor is forced to become strictly imaginary, which, in turn, leads to a violation of some of the stability criteria we discuss below.} The minus sign in \eqref{eq:scale_factor_gen} gives $a > 0$ on both Lorentzian branches, with the positive branch at $t_B$ continued along the $U$-contour to $t_K$.
\begin{figure}[htbp]
\centering
\definecolor{lorentzian}{RGB}{170,130,0}
\input{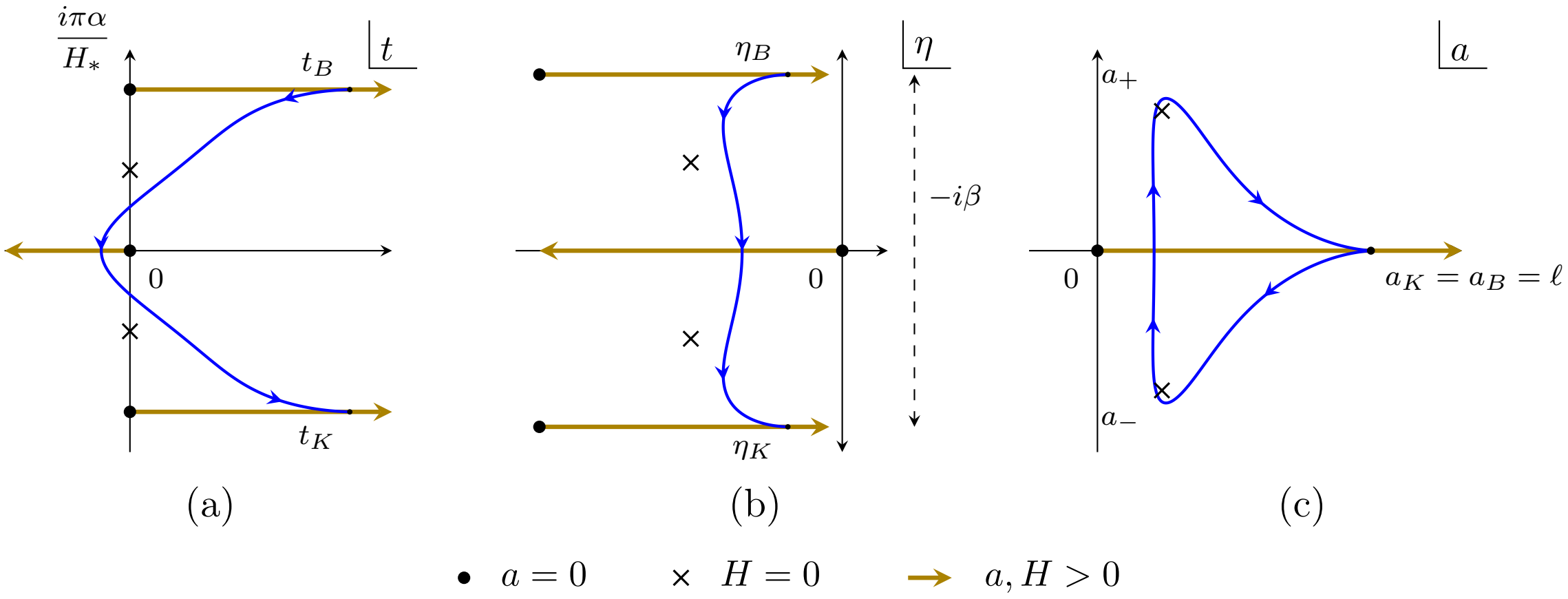}
\tikzset{
    fluid projection/.style={scale=.73,>=stealth,baseline={(0,0)}},
    singularity/.style={circle,draw=black,fill=black,inner sep=0pt,minimum size=3pt},
    turning point/.style={cross out,draw=black,semithick,inner sep=0pt,minimum size=3.5pt}
}
\newsavebox{\fluidTPanel}
\newsavebox{\fluidEtaPanel}
\newsavebox{\fluidAPanel}
\sbox{\fluidTPanel}{%
\begin{tikzpicture}[fluid projection]
    \fluidProperTimePoints
    \planemark{(3.8,3.05)}{\,t}
    \draw[->] (-1.65,0) -- (3.45,0);
    \draw[->] (0,-2.65) -- (0,2.65);
    \draw[lorentzian,very thick,->] (tBangK) -- +(3.45,0);
    \draw[lorentzian,very thick,->] (tBangB) -- +(3.45,0);
    \draw[lorentzian,very thick,<-] (-1.65,0) -- (0,0);
    \fluidProperTimePath
    \node[singularity,label={[font=\scriptsize]below right:$0$}] at (0,0) {};
    \node[singularity,label={[font=\scriptsize]above left:$\displaystyle\frac{i\pi\alpha}{H_*}$}] at (tBangK) {};
    \node[singularity] at (tBangB) {};
    \node[turning point] at (tTurnK) {};
    \node[turning point] at (tTurnB) {};
    \fill (tK) circle (1pt) node[above left] {\scriptsize $t_B$};
    \fill (tB) circle (1pt) node[below left] {\scriptsize $t_K$};
\end{tikzpicture}}
\sbox{\fluidEtaPanel}{%
\begin{tikzpicture}[fluid projection]
    \fluidConformalTimePoints
    \planemark{(1.45,3.05)}{\,\eta}
    \draw[->] (-4.3,0) -- (.60,0);
    \draw[<->] (0,-2.65) -- (0,2.65);
    \coordinate (etaEnd) at (-.17,0);
    \draw[lorentzian,very thick,->] (etaBangK) -- (etaEnd |- etaK);
    \draw[lorentzian,very thick,->] (etaBangB) -- (etaEnd |- etaB);
    \draw[lorentzian,very thick,<-] (etaPast) -- (0,0);
    \fluidConformalTimePath
    \node[singularity,label={[font=\scriptsize]below left:$0$}] at (0,0) {};
    \node[singularity] at (etaBangK) {};
    \node[singularity] at (etaBangB) {};
    \node[turning point] at (etaTurnK) {};
    \node[turning point] at (etaTurnB) {};
    \fill (etaK) circle (1pt) node[above left] {\scriptsize $\eta_B$};
    \fill (etaB) circle (1pt) node[below left] {\scriptsize $\eta_K$};
    \coordinate (betaArrow) at (.95,0);
    \draw[<->,dashed] (betaArrow |- etaK) -- (betaArrow |- etaB)
        node[pos=.35,right] {\scriptsize $-i\beta$};
\end{tikzpicture}}
\sbox{\fluidAPanel}{%
\begin{tikzpicture}[fluid projection]
    \fluidScaleFactorPoints
    \planemark{(5.15,3.05)}{\,a}
    \draw[->] (-.9,0) -- (4.8,0);
    \draw[->] (0,-2.65) -- (0,2.65);
    \draw[lorentzian,very thick,->] (0,0) -- (4.8,0);
    \node[singularity,label={[font=\scriptsize]below left:$0$}] at (0,0) {};
    \fluidScaleFactorPath
    \node[turning point,label={[font=\scriptsize]above left:$a_+$}] at (aPlus) {};
    \node[turning point,label={[font=\scriptsize]below left:$a_-$}] at (aMinus) {};
    \fill (aB) circle (1.5pt) node[below right] {\scriptsize $a_K=a_B=\ell$};
\end{tikzpicture}}
\noindent\usebox{\fluidTPanel}\hfill\usebox{\fluidEtaPanel}\hspace{9pt}\usebox{\fluidAPanel}\par
\vspace{0.1cm}
\noindent\makebox[\wd\fluidTPanel]{(a)}\hfill%
\makebox[\wd\fluidEtaPanel]{(b)}\hspace{9pt}%
\makebox[\wd\fluidAPanel]{(c)}
\par\vspace{0.2cm}
{\small
\tikz[baseline=-.5ex]{\node[singularity] {};} \enspace $a=0$
\qquad
\tikz[baseline=-.5ex]{\node[turning point] {};} \enspace $H=0$
\qquad
\tikz[baseline=-.5ex]{\draw[lorentzian,very thick,->,>=stealth] (0,0) -- (.42,0);} \enspace $a,H>0$\par}
\caption{The $U$-contour for radiation ($w = 1/3$, $\alpha = 1/2$) with $\ell = 3 a_*$. The FLRW time $t$ in (a), conformal time $\eta$ in (b), and scale factor $a$ in (c) are related by $\di \eta = \di t/a$ and \eqref{eq:scale_factor_gen}, with $t = \eta = 0$ at the ``central'' Big Bang. Blue arrows run from bra to ket. The scale factors at the turning points $\times$, where $H = 0$, are $a_\pm = a_* e^{\pm i\pi\alpha/2}$.}
\label{fig:u_contour_fluid}
\end{figure}
At the endpoints,
\begin{equation} \label{eq:px_u_endpoints_main}
    \ell = a_* \sinh^\alpha\!\left( \frac{H_* t_c}{\alpha} \right) \,, \quad
    H_K = H_B = H_* \coth\!\left( \frac{H_* t_c}{\alpha} \right) \,,
\end{equation}
in particular, $a$ and $H$ have the same positive value.

Before moving on to compute the action, let us discuss some of the stability properties of this contour.

\subsection{A criterion from stability of probe fields}\label{sec:probe_stability}\label{subsec:conformalmasscrit}
The choice of integration contours in quantum gravity is a complicated unresolved problem, see~\cite{DiazDorronsoro:2017hti,Feldbrugge:2017mbc,Witten:2021nzp,Banihashemi:2024aal,Jung:2025fbt,Blommaert:2025bgd,Caminiti:2026efx,Blommaert:2026jrh} for recent discussions. We do not attempt to resolve this question here, but we propose certain criteria that in our view are reasonable and allow us to interpret the resulting semiclassical solutions. There are two types of criteria that one may consider in our context. The first relates to the distribution with respect to the endpoint values of the fields. This criterion is, in a sense, classical. The second criterion is the stability of the path integral with respect to quantum fluctuations of the fields in the interior of the contour. This is relevant even if the classical endpoint values of the field are set to zero, or are being traced over. This criterion is related to the one-loop determinant and depends on the choice of integration contour of the fields in question. The two types of criteria are often related, but not in an obvious way.

We first consider a probe conformal field theory (CFT) on the background as a proxy for UV stability of a generic QFT mode. It is useful to introduce conformal time $\di \eta = \di t/a(t)$, in terms of which the metric reads
\begin{align} \label{eq:flrw_conformal_metric}
    \di s^2 = a^2(\eta) \left( -\di \eta^2 + \di x_i \di x^i \right) \,.
\end{align}
In this frame, the contour $\g$ from bra to ket prepares a thermal state for a spectator CFT on the unit spatial torus when its inverse temperature
\begin{align} \label{eq:conformal_inverse_temperature}
    \beta = i(\eta_K - \eta_B) = i \int_\g \frac{\di t}{a(t)}
\end{align}
is real and positive. The density operator is then proportional to $e^{-\beta\hat{H}}$, where $\hat{H}$ is the conformal Hamiltonian, which is independent of conformal time. To compute the inverse temperature for this contour, let us introduce a dimensionless integral that will appear often:
\begin{equation} \label{eq:px_period_main}
    \mathcal{I}_s \equiv i \int_U \frac{\di z}{\sinh^s(-z)} = 2 \sqrt{\pi} \cos\!\left( \frac{\pi s}{2} \right) \frac{\Gamma\!\left( \frac{1 - s}{2} \right)}{\Gamma\!\left( 1 - \frac{s}{2} \right)} \,.
\end{equation}
Here we have used the variable $z = H_* t/\alpha$ and deformed the $U$-contour to a Euclidean segment $z : i \pi \to -i \pi$ plus two Lorentzian segments that cancel. The inverse temperature is then
\begin{align} \label{eq:beta_p_u_contour}
    \beta_{U} = \frac{\alpha \mathcal{I}_\alpha}{H_* a_*} \,,
\end{align}
which is real and positive when $\alpha \in (0,2)$. In this paper we further restrict attention to $\alpha < 1$ and $w \leq 1$, so that the fluid satisfies the dominant energy condition for $\rho > 0$. So $\alpha \in [1/3,1)$ or $w \in (-1/3,1]$. If the temperature turned out to be negative, zero or just very high, it would imply that once the trace over the CFT modes is taken its contribution to the partition function would be divergent. This would then imply that the stress tensor of CFT modes in the bulk is very large and hence we cannot trust the solution. This happens, in particular, when one considers a {\it zero} contour, which does not circle any singularity of $a$ in $t$-plane. This is why we do not consider such contours.

Positivity of $\beta$ constrains the total conformal-time separation between the endpoints. We can introduce a stronger criterion by requiring high-energy states to be damped along every infinitesimal segment of the contour. Since evolution along such a segment is generated by $e^{-i\,\di\eta\,\hat{H}}$, this pointwise condition reads
\begin{align} \label{eq:local_conformal_condition}
    \Re(i \, \di \eta) > 0 \,.
\end{align}
Here $\di \eta$ is oriented from bra to ket, with the usual $i \epsilon$ tilt on Lorentzian segments. We call this the conformal probe criterion. Appendix~\ref{app:probe_ksw} compares it with the Kontsevich--Segal--Witten (KSW) criterion~\cite{Kontsevich:2021dmb,Witten:2021nzp}. We construct a representative of the $U$-contour satisfying the conformal criterion below.

This condition uses the Hamiltonian of a CFT on a flat metric after its fields have been rescaled. To make the field prescription explicit, consider a massless, conformally coupled spectator scalar $\chi$ with action
\begin{equation}
    S_\chi = -\frac{1}{2} \int \di^4 x \sqrt{-g} \left( g^{\mu\nu} \partial_\mu \chi \partial_\nu \chi + \frac{R}{6} \, \chi^2 \right) \,.
    \label{eq:stability_mass_covariant}
\end{equation}
The rescaled field $\sigma = a \chi$ has the action of a massless scalar on a flat background. For a real Fourier mode $\sigma$ with comoving wavenumber $k$, the exponent of the path integral $\int \mathcal{D} \sigma \, e^{iS_\sigma}$ reads
\begin{equation}
    iS_\sigma = \frac{i}{2} \int_\gamma \di \eta \left[ \left( \frac{\di \sigma}{\di \eta} \right)^2 -k^2 \sigma^2 \right] \,,
    \label{eq:stability_conformal_action}
\end{equation}
up to a boundary term, with all differentials oriented from bra to ket. For real $\sigma = a \chi$, the condition $\Im(\di \eta) < 0$ gives pointwise damping of both the time and spatial gradient terms. The prescription is natural for evolution by the conformal Hamiltonian and agrees with the usual real fields on the Lorentzian boundaries. Keeping the original $\chi$ field real gives a different prescription.

To move closer to a generic QFT, consider deforming the CFT with a positive mass term $m^2 > 0$. In terms of the rescaled field $\sigma = a \chi$, the Hamiltonian becomes time dependent:
\begin{equation}
    \hat{H}(\eta) = \hat{H}_{\text{CFT}} + \frac{m^2 a^2(\eta)}{2} \int \di^3 \bmx \, \hat{\sigma}^2 \,.
    \label{eq:stability_mass_hamiltonian}
\end{equation}
The corresponding path-integral exponent is
\begin{equation}
    iS_\sigma = \frac{i}{2} \int_\gamma \di \eta \left[ \left( \frac{\di \sigma}{\di \eta} \right)^2 -(k^2 + m^2 a^2) \sigma^2 \right] \,,
    \label{eq:stability_mass_action}
\end{equation}
with the same orientation and real-field prescription along $\gamma$ as above. Requiring the damping of the mass term at each point along the evolution gives $\Re(-i a^2 \di \eta) = \Im(a^2 \di \eta) < 0$, which we will call the mass criterion. This requirement is strictly necessary for large enough mass. If the mass is of order Hubble, mass term turning negative for a short period of time may not lead to any instability. Altogether we therefore require
\begin{align}
    \Im\!\left( \frac{\di t}{a} \right) = \Im(\di \eta) < 0 \,, \tag{\text{conformal criterion}} \label{eq:conformal_test} \\
    \Im(a \, \di t) = \Im(a^2 \di \eta) < 0 \,. \tag{\text{mass criterion}}
    \label{eq:stability_mass_test}
\end{align}

For every $0 < \alpha < 1$, explicit curves satisfying both criteria are given by
\begin{equation}
    z(y) = -r\cos y + iy \,, \quad y : \pi \to -\pi \,, \quad
    0 < r < \cot\!\left(\frac{\pi\alpha}{2}\right) \,.
    \label{eq:mass_sinh_analytic_contour}
\end{equation}
The curves join the two Lorentzian branches at $y=\pm\pi$, with the usual $i\epsilon$ tilt on the Lorentzian segments implied. To verify \eqref{eq:conformal_test}-\eqref{eq:stability_mass_test}, write $a=A+iB$. Along \eqref{eq:mass_sinh_analytic_contour},
\[
    -\sinh z = \sinh(r\cos y)\cos y - i\cosh(r\cos y)\sin y \,.
\]
The real part is nonnegative, so $|\arg a|\leq\pi\alpha/2$. The imaginary part has sign opposite to $\sin y$. Hence
\[
    A > 0 \,, \quad |B| \leq A\tan\!\left(\frac{\pi\alpha}{2}\right) \,, \quad B\sin y \leq 0 \,.
\]
Using $\di z=(r\sin y+i)\,\di y$ with $\di y<0$, we obtain
\[
    \begin{aligned}
        -\Im\!\left(\frac{\di z}{a}\right)
        &= \frac{A-rB\sin y}{|a|^2}\,(-\di y) > 0 \,, \\
        -\Im(a\,\di z)
        &= (A+rB\sin y)\,(-\di y) \\
        &\geq A\left[1-r\tan\!\left(\frac{\pi\alpha}{2}\right)\right](-\di y) > 0 \,.
    \end{aligned}
\]
Since $\di t=(\alpha/H_*)\,\di z$, this shows both criteria are satisfied. We illustrate the local restrictions on curves imposed by both criteria in Fig.~\ref{fig:mass_sinh_contour}. While in the current case we could find a curve connecting bra and ket boundaries that satisfies both criteria throughout, in \S\ref{sec:models_and_actions} we will encounter situations where the mass criterion is more restrictive, and no deformation of the $U$-contour can satisfy both conditions.

\begin{figure}
    \centering
    \includegraphics[width=0.70\linewidth]{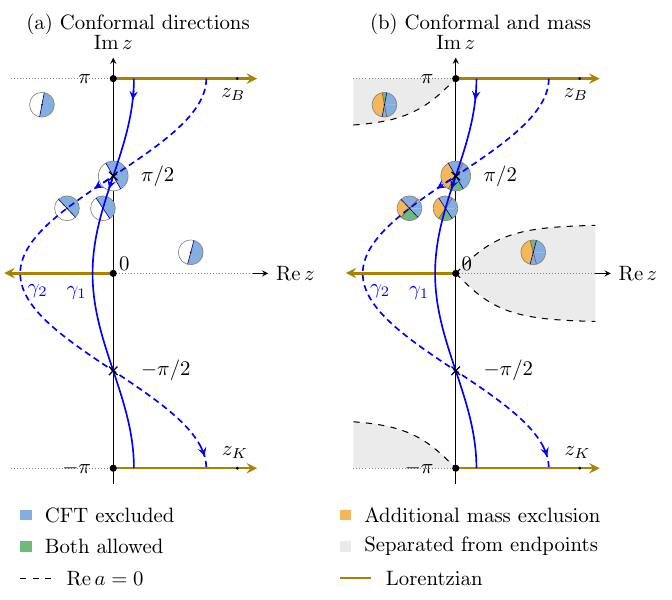}
    \caption{
    Deformations of the $U$-contour for dust ($w=0$, $\alpha=2/3$) in the complex $z = H_* t/\alpha$ plane. The solid blue curve ($r=1/3$) passes both tests. The dashed blue curve passes only the \eqref{eq:conformal_test}. Nearly Lorentzian segments connecting $z_B$ and $z_K$ to points on the blue curves close to the lines $\Im z = \pm \pi$ are suppressed and don't change the conclusion. The disks show the allowed and excluded tangent directions at their centers. Blue denotes directions excluded by the \eqref{eq:conformal_test}, amber the additional directions excluded by the \eqref{eq:stability_mass_test}, and green the directions allowed by both. On the black dashed lines $\Re a = 0$, so $a\,\di t=-(\Im a)^2\,\di t/a$ and the two criteria cannot hold simultaneously, so we cannot enter these regions.}
    \label{fig:mass_sinh_contour}
\end{figure}

In this subsection we studied perturbations of probe fields. Perturbations of the background field that models the fluid require more care because they mix with gravity. We comment on the long-wavelength behavior of these perturbations in \S\ref{ref:summaryandoutlook} and leave a full analysis for future work.

We now turn to the contribution of these bra-ket wormholes to the density matrix of the universe. At leading order this is determined by the on-shell action, which depends on the microscopic realization of the fluid.

\section{Microscopic models}\label{sec:models_and_actions}
It turns out that simply knowing the classical fluid's equation of state is not sufficient to determine the action. Below we will see explicit examples where different microscopic realizations give different answers, despite having the same equation of state. It should be possible to compute the action using a more complete EFT description of fluids along the lines of \cite{Crossley:2015evo,Nicolis:2013lma}, but for now we are going to use specific microscopic models. 

We start by considering a flexible class of theories described by a shift symmetric scalar with a $P(X)$ action \cite{Garriga:1999vw}. After describing the generalities of such models, and of the density matrix we will compute, we focus on two examples: namely monomial $P(X) = X^n$ models, and the Dirac--Born--Infeld model \cite{Silverstein:2003hf,Chen:2006nt}. The first produces suppression due to a positive Euclidean action, which is avoided by the DBI model which has a zero classical action. We then present a model based on a conformally coupled scalar with a quartic coupling. Depending on the parameters, it can give a positive classical weight in the exponent, which favors large universes and a large Hubble parameter, and which can dominate over the HH saddle. We then discuss wormholes supported by Casimir energy, which dominates the dynamics in the case of small universes at nucleation.

For each model we consider, we comment on the stability of probe fields as discussed in \S\ref{subsec:conformalmasscrit} and additional conditions that come from the UV modes of perturbations of the field that realizes microscopically the fluid.

\subsection{Shift symmetric fluids: generalities}\label{sec:axion_wormhole}
We start by giving some generalities on $P(X)$ theories, which we will use for our first two examples. They are given by a shift-symmetric scalar $\chi$ with action \cite{Garriga:1999vw},
\begin{align} \label{eq:px_action_general}
    S_\chi = \int \di^4 x \sqrt{-g} \, P(X) \,, \quad
    X \equiv -\frac{1}{2} g^{\mu\nu} \pd_\mu \chi \pd_\nu \chi \,.
\end{align}
These describe a fluid with an energy-momentum tensor\footnote{After a constant field rescaling, $\chi$ describes the Goldstone phase of a zero-temperature relativistic superfluid \cite{Son:2002zn}; $\sqrt{2 X}$ is proportional to its chemical potential, with the conversion fixed by the phase normalization. A finite-temperature superfluid requires an additional entropy-carrying normal component \cite{Nicolis:2011cs}, which is absent here.}
\begin{align} \label{eq:px_stress_tensor}
    T_{\mu\nu}
    &= P_X \pd_\mu \chi \pd_\nu \chi + P g_{\mu\nu}
    = (\rho_\chi + p_\chi) u_\mu u_\nu + p_\chi g_{\mu\nu} \,,
    \\*
    \label{eq:px_fluid_dictionary}
    u_\mu &= \frac{\pd_\mu \chi}{\sqrt{2 X}} \,, \quad
    p_\chi = P(X) \,, \quad
    \rho_\chi = 2 X P_X - P(X) \,.
\end{align}
Here $P_X \equiv \di P/\di X$. The shift symmetry implies a conserved current and, for a homogeneous profile $\chi(t)$ on the FLRW background \eqref{eq:FLRWflat}, a conserved canonical momentum,
\begin{align} \label{eq:px_shift_charge}
    \nabla_\mu\!\left( P_X \nabla^\mu \chi \right) = 0 \quad \Longrightarrow \quad
    \pi_\chi \equiv a^3 P_X \dot{\chi} = \mathrm{const.}
\end{align}
Small fluctuations propagate with sound speed
\begin{align} \label{eq:px_sound_speed}
    c_s^2 = \frac{P_X}{P_X + 2 X P_{XX}} \,, \quad
    P_{XX} \equiv \di^2 P/\di X^2 \,.
\end{align}
On a Lorentzian timelike background, the usual two-derivative stability conditions are $P_X > 0$ and $P_X + 2 X P_{XX} > 0$; subluminal propagation additionally requires $c_s^2 \leq 1$.

We want to compute the bra-ket wormhole contribution to the density matrix. Since this theory has a conserved charge which is determined by the boundary value of the canonical momentum, it is natural to compute the density matrix in this basis: $\varrho(\pi_K,\pi_B;\ell)$. To impose real scalar momenta $\pi_K$ and $\pi_B$ at fixed $a_K = a_B = \ell$, we Legendre transform the Dirichlet action at both endpoints. This gives
\begin{equation} \label{eq:momentum_action_def}
    S_\pi = S_D - [\pi_\chi \chi]_B^K \,, \quad
    S_D = S_{\text{bulk}} + S_{\text{GHY}} \,.
\end{equation}
Here $S_{\text{GHY}}$ is the Gibbons--Hawking--York term. On the unit torus, with unit lapse, the Dirichlet action is
\begin{equation} \label{eq:scalar_minisuperspace_action_main}
    S_D = \int_\g \di t \left[ -3 \Mpl^2 a \dot{a}^2 - a^3 V_* + a^3 P(X) \right] \,, \quad
    X = \frac{\dot{\chi}^2}{2} \,.
\end{equation}
The density matrix is then
\begin{equation} \label{eq:rho_def}
    \varrho(\pi_K,\pi_B;\ell) = \int_{\pi_B,\ell}^{\pi_K,\ell} \mathcal{D} \chi \, \mathcal{D} g \, e^{iS_\pi} \,.
\end{equation}
The scalar endpoint values are integrated over, with their Fourier phases included in \eqref{eq:momentum_action_def}. The action is shift symmetric; therefore, the integration over this zero mode produces $\delta(\pi_K - \pi_B)$, enforcing the conserved momentum $\pi_K = \pi_B = \pi_\chi$. Keeping only the leading semiclassical contribution,
\begin{equation} \label{eq:rho_momentum_saddle}
    \varrho(\pi_K,\pi_B;\ell) \propto \delta(\pi_K - \pi_B) e^{iS_\pi(\pi_K;\ell)} \,,
\end{equation}
where $S_\pi(\pi_K;\ell)$ is evaluated on the solution with $a_K = a_B = \ell$ and scalar momentum $\pi_K$.

For any $P(X)$ theory on a spatially flat FLRW geometry, the Friedmann equations imply that the on-shell integrand of \eqref{eq:scalar_minisuperspace_action_main} is $-2 \Mpl^2 \, \di(a^3 H)/\di t$. The Dirichlet action is therefore the boundary term
\begin{equation} \label{eq:onshell_bulk_scalar_main}
    S_D = -2 \Mpl^2[a^3 H]_B^K \,,
\end{equation}
and the momentum-basis action becomes
\begin{equation} \label{eq:onshell_boundary_main}
    S_\pi(\pi_K;\ell) = -2 \Mpl^2[a^3 H]_B^K - \pi_K \Delta \chi \,, \quad
    \Delta \chi = \chi_K - \chi_B \,.
\end{equation}
On the $U$-contour of \S\ref{sec:generic_fluid}, both $a_K = a_B = \ell$ and $H_K = H_B$, so $S_\pi = -\pi_K \Delta \chi$. We will often refer to $\Delta \chi$ as displacement. For real $\pi_K$, the magnitude of the semiclassical weight is controlled by $\Re(iS_\pi) = \pi_K \Im\Delta \chi$, with negative and positive values giving suppression and enhancement, respectively. Either requires $\Im\Delta \chi \neq 0$, so the scalar cannot be real at both boundaries.\footnote{Complex scalar boundary values are natural in saddles contributing to ordinary thermal density matrices at fixed real momentum. Appendix~\ref{app:thermal_px} illustrates this with a standard fixed temperature Schwinger--Keldysh contour.} In the $P(X)$ examples we discuss below, this displacement turns out to be independent of the conserved charge, and this causes the Dirichlet problem to be degenerate. This situation is somewhat similar to the de Sitter JT wormholes \cite{Fumagalli:2024msi}, where a zero mode was present in the Dirichlet or Neumann boundary conditions. In the present model we understand that the zero mode with Neumann boundary conditions follows from the conservation of the charge, so we can work with such a density matrix in the fixed-charge sector.

As done in \cite{Fumagalli:2024msi}, one can also use the Wigner distribution \cite{Wigner:1932eb}, fixing the mean field $\bar{\chi} = (\chi_K + \chi_B)/2$ and its conjugate momentum $\bar{\pi}$:
\begin{equation}
    \begin{aligned}
        W(\bar{\chi},\bar{\pi};\ell)
        &= \int \di \Delta \chi \, e^{-i\bar{\pi}\Delta\chi}
        \varrho\!\left( \bar{\chi} + \frac{\Delta \chi}{2},
        \bar{\chi} - \frac{\Delta \chi}{2};\ell \right) \,, \\
        S_W &= S_D - \bar{\pi} \Delta \chi \,,
    \end{aligned}
    \label{eq:px_wigner_prescription_main}
\end{equation}
for which a solution without unfixed modes exists. Varying $\Delta \chi$ at fixed $\bar{\chi}$, $\bar{\pi}$ and $\ell$ gives $(\pi_K + \pi_B)/2 = \bar{\pi}$. On a shift-symmetric saddle, momentum conservation then gives $\pi_K = \pi_B = \bar{\pi}$, so $S_W = S_\pi$. The Wigner distribution is independent of $\bar{\chi}$ and gives the same leading momentum weight as \eqref{eq:rho_momentum_saddle}.

While the Dirichlet problem presents a zero mode and the action cannot be computed, one can still obtain the density matrix by inverse Fourier transformation of the momentum density matrix. Using \eqref{eq:rho_momentum_saddle}, we obtain
\begin{equation} \label{eq:rho_field_basis}
    \begin{aligned}
        \varrho(\chi_K,\chi_B;\ell)
        &= \int\frac{\di \pi_K \, \di \pi_B}{2 \pi} \,
        e^{i\pi_K\chi_K-i\pi_B\chi_B} \varrho(\pi_K,\pi_B;\ell) \\
        &\propto \int\frac{\di \pi_\chi}{2 \pi} \,
        e^{iS_\pi(\pi_\chi;\ell)+i\pi_\chi\Delta \chi} \,.
    \end{aligned}
\end{equation}
The momentum-conserving delta function removes the mean field from the Fourier phase, leaving dependence only on $\Delta \chi$, as required by shift symmetry.

Having set the stage, we now turn to computing the density matrix \eqref{eq:rho_def} in three models.
\subsection{Monomial \texorpdfstring{$P(X)$}{P(X)} models}\label{sec:monomial_px}
As the simplest example, we consider fluids with a constant speed of sound, which give a geometry that is the one we discussed in \S\ref{sec:generic_fluid}. This can be achieved by monomial $P(X)$ models. We take
\begin{align} \label{eq:px_power_law}
    P(X) = c_n X^n \,, \quad
    c_n > 0 \,, \quad
    n \geq 1 \,.
\end{align}
We define their complex continuation from real Lorentzian data with $X > 0$ along the $U$-contour. The fluid dictionary in \eqref{eq:px_fluid_dictionary}--\eqref{eq:px_sound_speed} gives
\begin{align} \label{eq:px_power_law_dictionary}
    w = c_s^2 = \frac{1}{2 n - 1} \,, \quad
    X \propto a^{-\frac{6}{2n-1}} \,, \quad
    \rho_\chi \propto a^{-3(1+w)} = a^{-\frac{6n}{2n-1}} \,.
\end{align}
Here $w$ refers to the scalar component, with the vacuum energy $V_*$ treated separately. Using \eqref{eq:scale_factor_gen}, the scale factor is
\begin{align} \label{eq:px_alpha_n}
    a(t) = a_* \sinh^\alpha\!\left( -\frac{H_* t}{\alpha} \right) \,, \quad
    \alpha = \frac{2}{3(1 + w)} = \frac{2 n - 1}{3 n} \,.
\end{align}
The range $n \geq 1$ satisfies the Lorentzian stability and subluminality conditions stated above and gives $1/3 \leq \alpha < 2/3$. The cases $n = 1$ and $n = 2$ describe stiff and radiation-like fluids, respectively; $n \to \infty$ approaches dust.

For $\pi_\chi \ne 0$, momentum conservation fixes the nucleation size:
\begin{equation} \label{eq:px_aeq_charge_main}
    a_*^3 = \frac{1}{\sqrt{2} \, n c_n} \left( \frac{(2 n - 1) c_n}{3 \Mpl^2 H_*^2} \right)^{\frac{2n-1}{2n}}|\pi_\chi| \,.
\end{equation}
Using \eqref{eq:px_shift_charge} and the period formula \eqref{eq:px_period_main}, we obtain
\begin{equation} \label{eq:px_u_periods_main}
    \beta = \frac{\alpha \mathcal{I}_\alpha}{H_* a_*} > 0 \,, \quad
    \Delta \chi = -\frac{2 i \Mpl^2 H_* a_*^3}{\pi_K} \mathcal{I}_{1/n} \,.
\end{equation}
Notice that plugging \eqref{eq:px_aeq_charge_main} into this equation makes the conserved charge $\pi_\chi$ disappear from the displacement. This is different from what happens to the same theory on a flat-space Schwinger--Keldysh contour and is what renders the Dirichlet problem degenerate. 

Let us now move to the action on the $U$-contour. Substituting the displacement into $S_\pi = -\pi_K \Delta \chi$ gives
\begin{align} \label{eq:px_u_wigner_main}
    iS_\pi
    &= -2 \Mpl^2 H_* a_*^3 \mathcal{I}_{1/n}
    = -\mathcal{A}_n|\pi_K| \,,
    \\*
    \label{eq:px_suppression_coefficient}
    \mathcal{A}_n
    &\equiv \frac{\sqrt{2} \Mpl^2 H_*}{n c_n}
    \left( \frac{(2 n - 1) c_n}{3 \Mpl^2 H_*^2} \right)^{\frac{2n-1}{2n}}
    \mathcal{I}_{1/n} > 0 \,.
\end{align}
At leading semiclassical order, the density matrix is therefore
\begin{equation} \label{eq:px_u_wigner_distribution_main}
    \varrho(\pi_K,\pi_B;\ell) \propto \delta(\pi_K - \pi_B) \exp[-\mathcal{A}_n|\pi_K|] \,.
\end{equation}
Every finite $n \geq 1$ suppresses large $|\pi_K|$, or equivalently large nucleation volume $a_*^3$ at fixed $H_*$ and $c_n$. The suppression scale and its geometric interpretation are discussed below.

Regarding stability of probe matter on these backgrounds, these models satisfy the CFT and positive-mass probe conditions of \S\ref{sec:probe_stability}, since the geometry is exactly the one discussed there.

\subsubsection*{The canonical scalar limit: axion wormholes}\label{sec:canonical_limit}
The canonical limit $P(X) = X$ describes a massless scalar and realizes a stiff fluid, $w = 1$. For compact $\chi$, the geometry is an axion wormhole on a torus spatial slice, a cosmological analog of the Giddings--Strominger solution \cite{Giddings:1987cg}.\footnote{The Euclidean scalar two-form duality involves Poisson resummation over flux sectors~\cite{Witten:2026twr}. For the role of axion boundary conditions in selecting wormhole saddles, see~\cite{Hallsten:2026ptj}.} The solution, characteristic nucleation size and scalar displacement are
\begin{align}
    a(t) &= a_* \sinh^{1/3}(-3 H_* t) \,,
    &
    \chi(t) &= \chi_0 - \Mpl \sqrt{\frac{2}{3}} \operatorname{sgn}(\pi_\chi)
    \log\tanh\!\left( -\frac{3 H_* t}{2} \right) \,,
    \label{eq:bg_solutions_stiff_main} \\
    a_*^3 &= \frac{|\pi_\chi|}{\sqrt{6} \Mpl H_*} \,,
    &
    \Delta \chi &= -2 \pi i \sqrt{\frac{2}{3}} \Mpl\operatorname{sgn}(\pi_K) \,.
    \label{eq:integration_constants_wigner}
\end{align}
Here $\chi_0$ is an integration constant. The monodromy of the logarithm along the $U$-contour gives the scalar displacement in \eqref{eq:integration_constants_wigner}. The scalar develops a nonzero imaginary part, as in the wormhole solutions discussed in \cite{Maldacena:2026jqd,DiUbaldo:2026rly}. The leading density matrix for a noncompact scalar is
\begin{equation} \label{eq:wigner_function_u_main}
    \varrho(\pi_K,\pi_B;\ell) \propto \delta(\pi_K - \pi_B) \exp\!\left[ -2 \pi \sqrt{\frac{2}{3}} \Mpl|\pi_K| \right] \,.
\end{equation}

\subsubsection*{Suppression of large universes}
For every finite monomial considered above, the $U$-contour exponent is negative and the leading weight decreases exponentially with the nucleation volume,
\begin{equation} \label{eq:px_volume_suppression}
    e^{iS_\pi} = \exp\!\left[ -2 \mathcal{I}_{1/n} \Mpl^2 H_* a_*^3 \right] \,.
\end{equation}
The magnitude of the exponent becomes order unity at the following typical nucleation scale:
\begin{equation} \label{eq:px_typical_nucleation_scale}
    a_{*,\text{typ}} \sim \left( \frac{1}{\Mpl^2 H_*} \right)^{1/3} = \left( \ell_{\text{Pl}}^{\,2} H_*^{-1} \right)^{1/3} \,, \quad
    \ell_{\text{Pl}} \equiv \Mpl^{-1} \,,
\end{equation}
up to numerical factors depending on $n$. This is a weighted geometric mean of the Planck length and the Hubble radius, satisfying $\ell_{\text{Pl}} \ll a_{*,\text{typ}} \ll H_*^{-1}$ for $H_* \ll \Mpl$. For a noncompact scalar, this is also the characteristic scale of the leading diagonal momentum weight with measure $\di \pi_K$ at fixed $\ell$.

These models therefore favor small nucleation volumes at the classical level. For universes nucleated at this scale, however, the one-loop Casimir contribution of conformal fields to the partition function can become large enough that its backreaction on the geometry must be included, as we discuss in \S\ref{sec:small_universes_casimir}. We now turn to other matter theories and contours in search of unsuppressed large universes that might compete with the Hartle--Hawking saddle.

\subsection{DBI model}\label{sec:dbi_ua_main}
We now consider a model where the classical suppression found earlier is absent. In the monomial models, the suppression of large universes in \eqref{eq:px_volume_suppression} comes from the imaginary displacement of the scalar produced in the complex part of the contour at early times, in particular close to the singularity at $t = 0$, where $\dot{\chi} \propto a^{-3w}$ by \eqref{eq:px_power_law_dictionary}. This suggests considering matter that behaves like dust at small $a$. Then $\dot{\chi}$ stays finite, so the contribution to $\Delta \chi$ from a small detour around $t = 0$ vanishes as the detour shrinks. If the field kept that velocity, however, the imaginary proper time separation between the bra and ket would still give a displacement $\Delta \chi = \dot{\chi}(t_K - t_B)$ coming from late times. Indeed this is what happens for pressure-less dust which can be modeled by heavy particles with action proportional to the geodesic length. This motivates us to look for a model in which the sound speed grows as the universe expands and the scalar slows down.

A natural candidate is the Dirac--Born--Infeld (DBI) model, which has been widely used in cosmology~\cite{Bilic:2001cg,Silverstein:2003hf,Alishahiha:2004eh,Chen:2006nt}. Its Lagrangian is characterized by a tension $T > 0$ and reads
\begin{equation} \label{eq:dbi_px_main}
    P_{\text{DBI}}(X) = T \left( 1 - \sqrt{1 - \frac{2 X}{T}} \right) \,.
\end{equation}

To study the classical solutions of this model, it is useful to introduce the Lorentz factor $\Gamma_D \equiv P_X$. The conserved momentum in \eqref{eq:px_shift_charge} is then $\pi_\chi = a^3 \Gamma_D \dot{\chi}$. Eliminating $\dot{\chi}$ from the definition of $\Gamma_D$ gives, on the expanding branch,
\begin{equation} \label{eq:dbi_charge_main}
    \Gamma_D = (1 - \dot{\chi}^2/T)^{-1/2} = \sqrt{1 + \frac{\pi_\chi^2}{Ta^6}} \,.
\end{equation}
The velocity, density, and sound speed then follow as functions of $a$,
\begin{equation*}
    \dot{\chi} = \frac{\pi_\chi}{a^3 \Gamma_D} = \frac{\pi_\chi c_s}{a^3} \,, \quad
    \rho_\chi = T(\Gamma_D - 1) \,, \quad
    c_s = w = \Gamma_D^{-1} \,.
\end{equation*}
As $a \to 0$ at fixed nonzero momentum, $c_s \simeq \sqrt{T} \, a^3/|\pi_\chi|$. The factor of $a^3$ cancels in $\dot{\chi}$, so the field approaches a finite velocity while its density dilutes like dust,
\begin{equation} \label{eq:dbi_early_time_main}
    \rho_\chi \propto a^{-3} \,, \quad
    c_s = w \to 0 \,, \quad
    \dot{\chi} \to \operatorname{sgn}(\pi_\chi) \sqrt{T} \,.
\end{equation}
At large $a$, the vacuum energy density $V_*$ dominates and the geometry approaches de Sitter with Hubble parameter $H_*$ given by \eqref{eq:fluid_scales}. In the same limit, $\chi$ behaves as a free massless scalar,
\begin{equation} \label{eq:dbi_late_time_main}
    P_{\text{DBI}}(X) \simeq X \,, \quad
    \rho_\chi \propto a^{-6} \,, \quad
    c_s = w \to 1 \,.
\end{equation}
The field thus rolls at finite speed in the dust regime and slows as $\dot{\chi} \simeq \pi_\chi/a^3$ once $c_s$ approaches one. As we discussed above, this suggests that the displacement can be suppressed. 

We now construct a bra-ket wormhole supported by DBI matter. For $0 < T < V_*/2$, a simple example is the $U$-contour shown in Fig.~\ref{fig:dbi_ua_main}. As we explain in Appendix~\ref{app:dbi_contour_details}, the displacement of $\chi$ along this contour is exactly zero. In particular, the contributions from the horizontal legs in the $t$-plane cancel because they follow the same branch of the field in opposite directions.

\begin{figure}[!t]
\centering
\includegraphics[width=\linewidth]{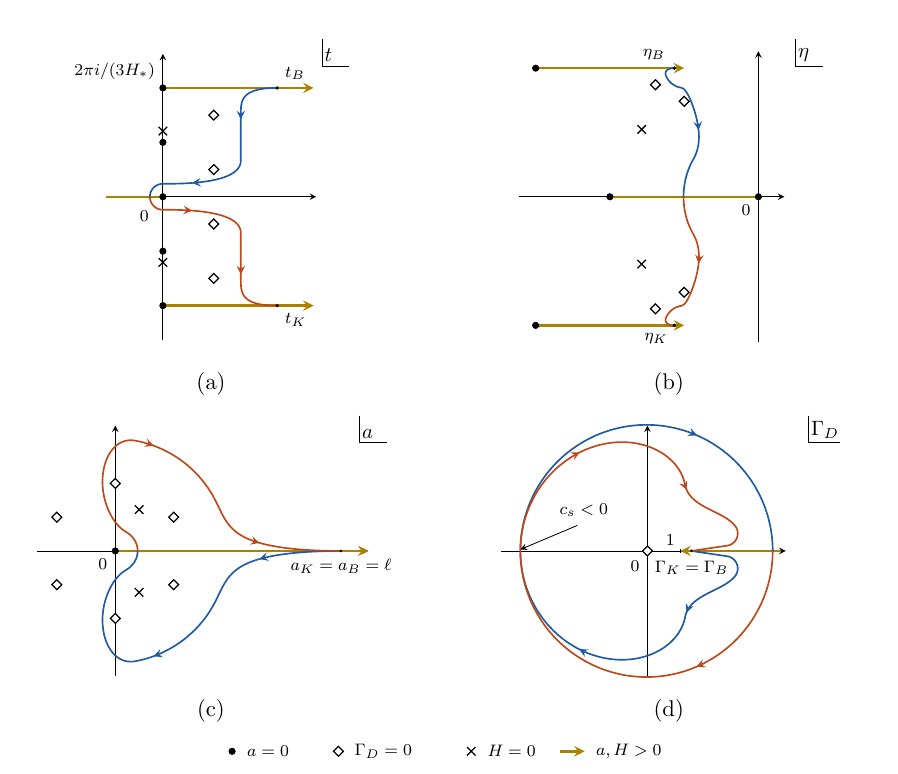}
\caption{Projections of the DBI $U$-contour at $T = V_*/4$. From bra to ket, blue traces the first clockwise turn about $\Gamma_D = 0$ and red the second. Both turns reach the marked $c_s < 0$ crossing in (d) near the minimum of $|a|$. The radius in (d) is rescaled and the endpoint segments are schematic.}
\label{fig:dbi_ua_main}
\end{figure}

The two expanding boundaries are separated in conformal time, with
\begin{equation} \label{eq:dbi_ua_properties_main}
    a_K = a_B = \ell \,, \quad H_K = H_B \,, \quad \beta > 0 \,, \quad \chi_B = \chi_K \,.
\end{equation}
As in the monomial models, the Dirichlet action in \eqref{eq:onshell_bulk_scalar_main} vanishes because $a$ and $H$ have the same values at the two boundaries. The scalar displacement also vanishes, so \eqref{eq:onshell_boundary_main} gives
\begin{equation} \label{eq:dbi_ua_actions_main}
    S_D[U] = S_\pi[U] = 0 \quad \Longrightarrow \quad
    \varrho(\pi_K,\pi_B;\ell) \propto \delta(\pi_K - \pi_B) \,.
\end{equation}
This density matrix will therefore show no preference for the values of $a_\nuc$ and $H_*$.

However, let us now consider the one-loop effects. In particular, let us assume that there is a set of light fields which we model by a CFT. Since the geometry can be conformally rescaled to a flat four-torus, CFTs provide a universal contribution to the to the norm of our state when we trace over their boundary values, in the form of thermal partition function,
\begin{equation}
    \varrho(\pi_K,\pi_B;\ell) \propto \delta(\pi_K - \pi_B) Z_{\text{CFT}}(\beta) \,.
    \label{eq:dbi_cft_trace_main}
\end{equation}
On this contour, the relevant inverse temperature $\beta \sim (H_* a_*)^{-1}$. A larger nucleation volume at the same $H_*$ thus corresponds to a higher temperature on the unit torus. For $\beta \ll 1$ the leading thermal term comes from the Casimir term $\log Z_{\text{CFT}} \propto \beta^{-3}$.\footnote{\label{fn:dbi_anomaly}On the DBI $U$-contour, the finite Weyl-anomaly contribution to the CFT partition function is $\Delta \log Z_{\text{an}} = \frac{2i\mathfrak{a}}{(4\pi)^2} \int_U \di t \, a^3 H^4 = 0$, where $\mathfrak{a}$ is the Euler-anomaly coefficient~\cite{Herzog:2013ed}. We show in Appendix~\ref{app:dbi_contour_details} that the integral vanishes, even though the anomalous stress tensor can be nonzero locally.} In terms of the nucleation volume this gives
\begin{equation}
    \log Z_{\text{CFT}} \simeq \mathfrak{c}_{\text{th}}(H_* a_*)^3 \,, \quad
    \beta \ll 1 \,,
    \label{eq:dbi_thermal_weight}
\end{equation}
where $\mathfrak{c}_{\text{th}} > 0$ depends on the CFT and the dimensionless period. Then the full density matrix is
\begin{equation}
    \varrho(\pi_K,\pi_B;\ell) \propto \delta(\pi_K - \pi_B) e^{\mathfrak{c}_{\text{th}}(H_*a_*)^3} \,.
    \label{eq:dbi_cft_weight_main}
\end{equation}

\subsubsection*{DBI scalar fluctuations and probes}
The varying sound speed that helped remove the classical suppression also changes how fluctuations propagate. In the monomial models $c_s$ was a positive constant, so a contour that damped the conformal spectators also damped fluctuations of the fluid. To test whether this still holds, we expand the DBI action in spatially flat gauge. At short wavelengths we find
\begin{equation}
    \begin{aligned}
        iS_{\chi,\text{bulk}}^{(2)}
        &= \frac{i}{2} \int_\g \di \eta \, \di^3 \bmx \, a^2
        \left[
        \Gamma_D^3(\pd_\eta \delta \chi)^2
        -\Gamma_D(\nabla \delta \chi)^2
        \right] \\
        &= \frac{i}{2} \int_\g \di \eta_s \, \di^3 \bmx
        \left[
        (\pd_{\eta_s} \chi_s)^2 - (\nabla \chi_s)^2
        \right] \,,
    \end{aligned}
    \label{eq:dbi_acoustic_action_main}
\end{equation}
where $\chi_s = a \Gamma_D \, \delta \chi$ and $\di \eta_s = c_s \, \di \eta$. We continue $c_s = 1/\Gamma_D$ from its positive value on the Lorentzian branch. The second line has the free conformal form \eqref{eq:stability_conformal_action}, with $\eta_s$ playing the role of conformal time. Taking $\chi_s$ real gives the evolution operator
\begin{equation}
    e^{-i\,\di\eta_s\hat{H}_{\text{CFT},\chi}} \,,
    \label{eq:dbi_acoustic_evolution_main}
\end{equation}
where $\hat{H}_{\text{CFT},\chi}$ is its positive free Hamiltonian. Positive-energy DBI modes are therefore damped when
\begin{equation}
    \Im(\di \eta_s) = \Im(c_s \, \di \eta) < 0 \,.
    \label{eq:dbi_acoustic_condition_main}
\end{equation}

The conformal spectator requires $\Im(\di \eta) < 0$. Fig.~\ref{fig:dbi_ua_main}(d) shows why the two conditions cannot hold everywhere on the $U$-contour. The path of $\Gamma_D$ winds twice around zero, so it must cross the negative real axis. There $c_s = 1/\Gamma_D < 0$, and a step that damps the spectator amplifies DBI modes of arbitrarily short wavelength because $\Im(\di \eta_s) > 0$. This winding persists under deformations of the $U$-contour that avoid the singularities. Since the DBI mode is an effective description one may imagine that this instability is cutoff at some UV scale, however, it does appear to be rather dangerous for the model.

To avoid this problem, for $T > V_*$, we can consider a second DBI contour, the \emph{$U'$-contour}, described in Appendix~\ref{app:dbi_contour_details}. Here $\Gamma_D$ has zero winding, and one can find paths that damp both the probe scalar and the short-wavelength DBI modes. On these paths $a$ and $H$ agree at both boundaries and the scalar displacement vanishes, so the classical action is zero (some of the monomial $P(X)$ models of \S\ref{sec:monomial_px} also admit a similar contour with zero action).

Let us make some comments on the mass probe condition on this contour: satisfying \eqref{eq:stability_mass_test} also requires $\Im(a^2 \di \eta) < 0$. This $U$-contour must cross the imaginary $a$ axis because it winds around singularities on that axis. The $U'$-contour also crosses it, as seen in Fig.~\ref{fig:dbi_h_plane_circuits}(d). There $a^2 < 0$, so any field rotation that damps the gradient term amplifies the mass term.

It must be emphasized that violating this mass condition is less harmful than violating the conformal condition, which would imply a ghost-type instability. The sign of the mass term alone does not settle whether the probe path integral converges. For example, if we consider a probe scalar with a positive quartic self-interaction, a negative mass squared shifts the minima away from the origin while the Hamiltonian remains bounded below. Moreover, this obstruction can be avoided in higher dimensions. The same winding rotates $a$ through a smaller angle and no longer forces the $U$-contour across the imaginary axis.

\subsection{Conformally coupled quartic scalar}\label{sec:quartic_main}
To look for saddles that produce a positive $iS_\pi$, favoring at the classical level large universes with large values of Hubble, we broaden the class of matter models by allowing interactions that break the scalar shift symmetry. Conformal matter is a natural choice because it gives the radiation equation of state in four dimensions and admits UV-complete realizations. We consider a conformally coupled scalar with a positive quartic potential, expressed in the Jordan frame\footnote{In the Einstein frame, the theory is equivalent to Einstein gravity coupled to a canonical scalar $\varphi$, with $\chi=\sqrt{6}\,\Mpl\tanh(\varphi/(\sqrt{6}\,\Mpl))$ and potential
\[
    V_E(\varphi) = V_* \cosh^4\!\left(\frac{\varphi}{\sqrt{6}\,\Mpl}\right)
    + 9\lambda \Mpl^4 \sinh^4\!\left(\frac{\varphi}{\sqrt{6}\,\Mpl}\right) \,.
\]
}
\begin{equation}
    S_\chi = \int \di^4 x \sqrt{-g} \left[ -\frac{1}{2}(\partial \chi)^2 - \frac{R \chi^2}{12} -\frac{\lambda}{4} \chi^4 \right] \,, \quad
    \lambda > 0 \,.
    \label{eq:stability_appendix_quartic_model}
\end{equation}
The matter action is classically Weyl invariant, up to a boundary term, under $g_{\mu\nu} \mapsto \Omega^2 g_{\mu\nu}$ and $\chi \mapsto \Omega^{-1} \chi$. We can rewrite the action on the flat FLRW background using the rescaled field $\sigma = a \chi$ and conformal time $\di \eta = \di t/a(t)$:
\begin{align}
    S_\sigma = \int \di \eta \left( \frac{\sigma'^2}{2} - \frac{\lambda}{4} \sigma^4 \right) \,.
\end{align}
The equation of motion for $\sigma$ and the Friedmann equations read
\begin{align}
    \sigma'' + \lambda \sigma^3 = 0
    & \quad \Longrightarrow \quad
    \frac{\sigma'^2}{2} + \frac{\lambda}{4} \sigma^4
    = \rho_* \equiv 3 \Mpl^2 H_*^2 a_*^4 \,,
    \label{eq:quartic_scalar_eom_main} \\*
    a'^2 = H_*^2(a^4 + a_*^4)
    & \quad \Longrightarrow \quad
    a'' = 2 H_*^2 a^3 \,.
    \label{eq:quartic_friedmann_main}
\end{align}
The scalar contributes a radiation density $\rho_*/a^4$, so the scale factor is given by the $\alpha = 1/2$ solution of \eqref{eq:scale_factor_gen}. To obtain $\beta > 0$, we consider the $U$-contour of Fig.~\ref{fig:u_contour_fluid}. Fig.~\ref{fig:quartic_u_main} shows its projections in the $a$ and $\sigma$ planes. Taking $\alpha = 1/2$ in the inverse temperature formula \eqref{eq:beta_p_u_contour}, we find
\begin{equation}
    \begin{gathered}
        a_K = a_B = \ell \,, \quad H_K = H_B > 0 \,, \\
        \beta = i(\eta_K - \eta_B) = \frac{\mathcal{I}_{1/2}}{2 H_* a_*} > 0 \,.
    \end{gathered}
    \label{eq:quartic_period_main}
\end{equation}
In real conformal time, Eq.~\eqref{eq:quartic_scalar_eom_main} describes a particle oscillating in a quartic potential. The simultaneous continuation $\sigma\to i\sigma$, $\eta\to i\eta$ preserves both the equation of motion and its first integral, so if we deform the $U$-contour to run along imaginary conformal time, we can follow a solution in which $\sigma$ oscillates along the imaginary axis. Its amplitude $\sigma_{\text{osc}}$ and period $\eta_{\text{osc}}$ are given by
\begin{equation}
    \sigma_{\text{osc}} = \left( \frac{4\rho_*}{\lambda} \right)^{1/4} \,, \quad
    \eta_{\text{osc}} = \frac{\mathcal{I}_{1/2}}{a_* H_*}
    \left( \frac{12 \lambda \Mpl^2}{H_*^2} \right)^{-1/4} \,.
    \label{eq:quartic_oscillation_main}
\end{equation}
Here $\mathcal{I}_{1/2}$ is defined in \eqref{eq:px_period_main}. It turns out that this cosmological model is integrable , Appendix~\ref{app:quartic_background} gives the exact solution in terms of Jacobi elliptic functions~\cite{Ivanov:2024nnd,Bars:2010zh} and its analytic continuation. Figure~\ref{fig:quartic_u_main}(c) follows the scalar from bra to ket in the quartic well after deforming the contour to have exactly imaginary conformal time. The field $\sigma$ undergoes a number of oscillations of order $\beta/\eta_{\text{osc}} \sim (\lambda \Mpl^2/H_*^2)^{1/4}$. Changing the coupling changes the number of oscillations and the sign of $\sigma_K-\sigma_B$. Depending on the value of $\lambda$, the action will therefore enhance or suppress the saddle's contribution. Let us now explain how.

In conformal time the kinetic term is $\sigma'^2/2$, so the momentum conjugate to $\sigma$ and its bra and ket values are
\begin{equation}
    \pi_\sigma = \sigma' \,, \quad
    \pi_B \equiv \pi_\sigma(\eta_B) \,, \quad
    \pi_K \equiv \pi_\sigma(\eta_K) \,.
    \label{eq:quartic_momentum_main}
\end{equation}
We again consider the density matrix in the momentum basis. For real bra and ket momenta in the range $\pi_{B,K}^2/2 \leq \rho_*$, Eq.~\eqref{eq:quartic_scalar_eom_main} gives the possible field values at either endpoint\footnote{It is also possible to find solutions with real oscillations and the same amplitude. However, they would require a real difference in the conformal times at the bra and ket endpoints, and therefore an imaginary $\beta$.}
\begin{equation}
    \sigma_{B,K} = \pm i \left| \frac{4 \rho_* - 2 \pi_{B,K}^2}{\lambda} \right|^{1/4}\,.
    \label{eq:quartic_endpoint_values_main}
\end{equation}

\begin{figure}[!tb]
 \centering
 \includegraphics[width=\linewidth]{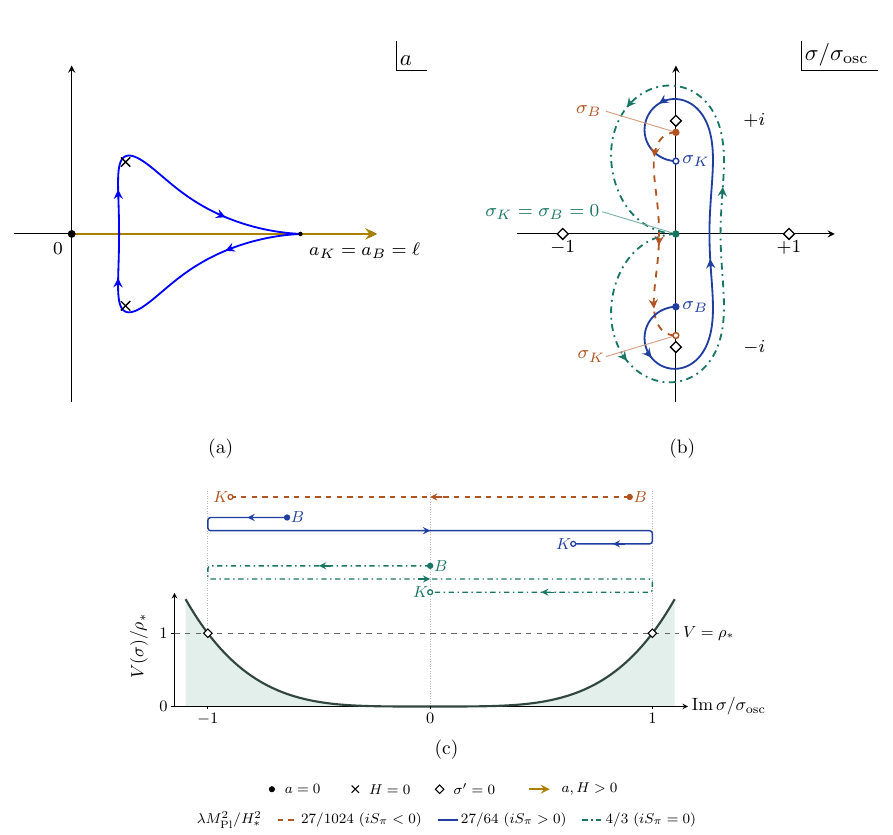}
 \caption{Projections of the quartic $U$-contour at $a_K = a_B = \ell = 3 a_*$.
 Panel (a) shows the common scale-factor trajectory. Panel (b) shows the normalized
 scalar trajectories $\sigma/\sigma_{\text{osc}}$ for three couplings, with equal
 real endpoint momenta $\pi_K = \pi_B > 0$. The imaginary-axis diamonds at $\pm i$
 mark the turning values. Between them, Eq.~\eqref{eq:quartic_scalar_eom_main}
 gives $\sigma'^2 \geq 0$ on the imaginary axis. For the zero-action example,
 the bra and ket endpoints coincide at the origin. Notice that increasing the coupling modifies the number of oscillations and can change the sign of $\sigma_K-\sigma_B$ with the sign of momentum fixed.
 Fig.~\ref{fig:u_contour_fluid}(a,b) shows the same contour in the $t$ and $\eta$ planes.
 Panel (c) shows the quartic well $V(\sigma)/\rho_*=(\Im \sigma/\sigma_{\text{osc}})^4$
 on the imaginary field axis after deforming the contour to imaginary conformal time, so that $\sigma$ oscillates between $\pm i \sigma_\text{osc}$.}
 \label{fig:quartic_u_main}
\end{figure}

Since the geometry is the radiation solution, this $U$-contour admits a representative on which both a conformal probe and its positive mass term are damped. For the scalar itself, it is easy to see that the canonically normalized fluctuations real in the Einstein frame propagate with $c_s = 1$, so they obey the same UV damping criterion as the conformal probe.\footnote{Keeping the Jordan frame fields real would instead define a different criterion, much as it happened with the conformally coupled scalar in \S\ref{sec:probe_stability}.}

We now turn to compute the action along this contour. Although we could consider Dirichlet boundary conditions here, for ease of comparison with the previous cases we again compute the contribution to the density matrix in the form \eqref{eq:rho_def}. As shown in Appendix~\ref{app:quartic_background}, the on-shell Dirichlet action and its Legendre transform $S_\pi = S_D - [\sigma \pi_\sigma]_B^K$ reduce to scalar boundary terms on the $U$-contour,
\begin{equation}
    S_D = \frac{1}{3}[\sigma \pi_\sigma]_B^K \,, \quad
    S_\pi = -\frac{2}{3}[\sigma \pi_\sigma]_B^K \,.
    \label{eq:quartic_actions_main}
\end{equation}
In the free limit $\lambda = 0$, Eq.~\eqref{eq:quartic_integral_action_appendix} gives $iS_\pi = -4\beta\rho_*/3$, so the saddle is suppressed. To see how the sign can change at finite coupling, consider the equal-momentum saddles in Fig.~\ref{fig:quartic_u_main}. Their endpoint fields are purely imaginary and conjugate, so Eq.~\eqref{eq:quartic_actions_main} gives $iS_\pi = (4/3)\pi_K \Im \sigma_K$. As the coupling increases, the endpoints sample different phases of the scalar oscillation, and the product $\pi_K \Im \sigma_K$ can change sign. Substituting the exact endpoint values from Eq.~\eqref{eq:quartic_jacobi_endpoint_appendix}, we obtain the simple diagonal action
\begin{equation}
    \left. iS_\pi \right|_{\pi_K=\pi_B} = \mathfrak{c}(g) \, \Mpl^2 H_* a_*^3 \,, \quad
    g = \frac{\mathcal{I}_{1/2}}{4} \left( \frac{12 \lambda \Mpl^2}{H_*^2} \right)^{1/4} \,,
    \label{eq:quartic_enhanced_actions_main}
\end{equation}
where the sign is controlled by an oscillating $O(1)$-function $\mathfrak{c}(g)$, defined in \eqref{eq:quartic_diagonal_action_generic_appendix}, which we plot in Fig.~\ref{fig:quartic_coupling_scan}. Furthermore, we show in \eqref{eq:quartic_momentum_action_appendix} that at fixed $\ell$ and $\pi_K + \pi_B$, the weight $iS_\pi$ decreases once we introduce a small difference between the momenta $\pi_K - \pi_B$.

Therefore, we conclude that \eqref{eq:quartic_enhanced_actions_main} implies an exponential enhancement of the density matrix near its diagonal, for $\mathfrak{c}(g) > 0$:
\begin{align}
    \varrho(\pi_K,\pi_B;\ell) \approx e^{\mathfrak{c}(g)\Mpl^2H_*a_*^3} \,.
\end{align}
At face value, this distribution is non-normalizable in the nucleation volume $a_*^3$ at fixed $H_*$. We return to this issue in \S\ref{ref:summaryandoutlook}.

\begin{figure}[H]
 \centering
 \includegraphics[width=.9\linewidth]{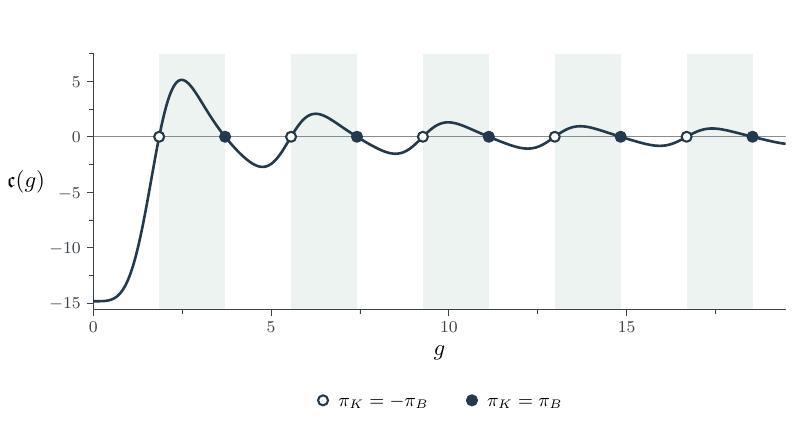}
 \caption{Diagonal action coefficient $\mathfrak{c}(g)$ from Eq.~\eqref{eq:quartic_diagonal_action_generic_appendix}.
 The shaded intervals have $iS_\pi > 0$, beginning with $\mathcal{I}_{1/2}/4 < g < \mathcal{I}_{1/2}/2$.
 At the open dots, an odd number of half-periods separates bra and ket.
 The field reverses its momentum, so the diagonal saddle runs between opposite turning points of the quartic well, where $\pi_K = \pi_B = 0$.
 At the filled dots, the field completes a whole number of oscillations and returns to its initial value and momentum.}
 \label{fig:quartic_coupling_scan}
\end{figure}

\subsection{Casimir wormholes}\label{sec:small_universes_casimir}
Let us return to the small nucleation volumes favored by the monomial models in \eqref{eq:px_volume_suppression}. At these sizes, one should reconsider whether universal effects from other matter, such as Casimir energy, can become important and modify the geometry. On a torus of unit coordinate volume, the Casimir energy density of a CFT scales like radiation,
\begin{equation}
    \rho_{\text{Cas}} = -\frac{\mathcal{C}}{a^4} \,,
    \label{eq:casimir_stress_main}
\end{equation}
with $\mathcal{C}$ determined by the field content and boundary conditions.\footnote{For one free real conformal scalar with periodic boundary conditions on the cubic torus, $\mathcal{C} \simeq 0.84$.} Without the CFT, the fluid density equals the vacuum energy density $V_*$ at $a = a_*$. The Casimir energy density reaches the same magnitude at a size $a_C$ given by
\begin{equation}
    |\rho_{\text{Cas}}(a_C)| = V_* \,, \quad
    a_C = \left( \frac{|\mathcal{C}|}{3 \Mpl^2 H_*^2} \right)^{1/4} \,.
    \label{eq:casimir_backreaction_threshold_main}
\end{equation}
If $a_* \ll a_C$, the Casimir energy density already dominates both the fluid and the vacuum energy in magnitude at $a_*$. For $|\mathcal{C}| \sim 1$ and $H_* \ll \Mpl$, the typical nucleation size of the monomial models, $a_{*,\text{typ}} \sim (\Mpl^2 H_*)^{-1/3}$ from \eqref{eq:px_typical_nucleation_scale}, lies well within this regime.

We must therefore consider the possibility that the wormhole is supported by Casimir energy itself. Let us then take $\mathcal{C} > 0$ and set the original fluid density to zero. The semiclassical Friedmann equation becomes
\begin{equation}
    H^2 = H_*^2 \left( 1 - \frac{a_C^4}{a^4} \right) \,.
    \label{eq:casimir_friedmann_main}
\end{equation}
The Casimir energy cancels $V_*$ at $a = a_C$ and fixes the nucleation size of the torus. The Lorentzian solution and its continuation to Euclidean time $t = -i \tau$ are
\begin{equation}
    a^2(t) = a_C^2 \cosh(2 H_* t) \,, \quad
    a^2(-i \tau) = a_C^2 \cos(2 H_* \tau) \,.
    \label{eq:casimir_cosh_main}
\end{equation}
We plot the contour that we will consider in Fig.~\ref{fig:casimir_contour_main}. On the real $t$ axis, the torus bounces at $a_C$ and approaches de Sitter space as it expands. If we follow the Euclidean section from the turning point, the torus shrinks to zero size at $H_* \tau = \pi/4$, where the geometry is singular.

Let $t_c > 0$ be the time at which the expanding torus reaches the boundary size $\ell$, so that $a(t_c) = \ell$. The contour in Fig.~\ref{fig:casimir_contour_main} joins the bra at $t_B = t_c$ to the ket at $t_K = -t_c$, avoiding the singularity. Along this contour, the scale factor changes sign between the bra and the ket, with $a_B = \ell$ and $a_K = -\ell$. But the geometry still glues smoothly, since it keeps the same induced metric, $a_B^2 = a_K^2 = \ell^2$. Along the contour shown, $|a| \ge a_C/\sqrt{2}$.\footnote{If we restore a canonical scalar with nonzero momentum, its stiff-fluid density grows as $a^{-6}$ and can overtake $|\rho_{\text{Cas}}|$ at small $|a|$. For $a_* \ll a_C$, this happens below the sizes reached on this contour.}

Evaluating the inverse conformal temperature on this contour gives
\begin{equation}
    \beta = i \int_\g \frac{\di t}{a} = \frac{B(1/4,1/2)}{2 H_* a_C} > 0 \,,
    \label{eq:casimir_beta_main}
\end{equation}
where $B$ is the Euler beta function.

\begin{figure}[htbp]
 \centering
 \includegraphics[width=\linewidth]{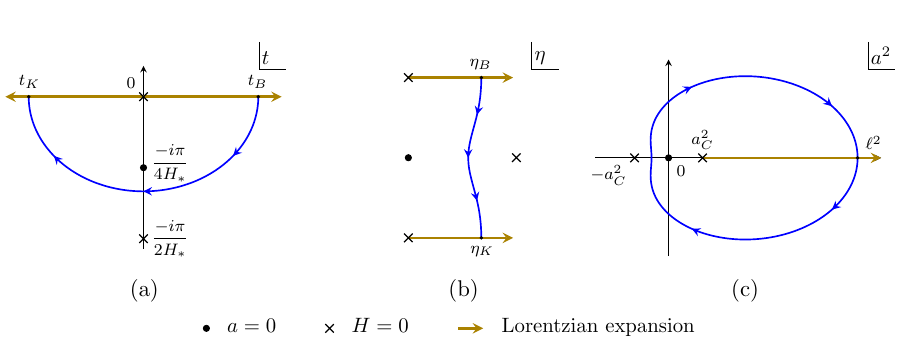}
\caption{The Casimir wormhole contour in the complex $t$, $\eta$, and $a^2$ planes for the solution~\eqref{eq:casimir_cosh_main}. Blue arrows run from bra to ket. In panel (c), both endpoints project to $a^2 = \ell^2$, with $a_B = \ell$ and $a_K = -\ell$.}
 \label{fig:casimir_contour_main}
\end{figure}

Along the contour shown, $\Im(\di \eta) < 0$ at each point, so the conformal probe criterion of \S\ref{sec:probe_stability} is satisfied. The winding around zero, however, forces the contour to cross the negative real $a^2$ axis. At the crossing, $\Im(\di \eta) < 0$ implies $\Im(a^2 \di \eta) > 0$, so a positive mass term cannot also be damped pointwise as required by \eqref{eq:stability_mass_test}.

We now want to compute the weight of the instanton prepared by such a wormhole. This case is slightly different from what we had before. The density matrix will still depend on the Hubble parameter $H_*$ and the size at nucleation $a_C$. However, this size is now also fixed in terms of $H_*$ and $\Mpl$, similarly to what happens in the HH case. We can still interpret this density matrix as giving a probability for nucleating a universe with a certain value of $H_*$.

To compute this contribution, we consider many free conformal fields, each with a negative Casimir energy of order one, and take $1 \ll \mathcal{C} \ll (\Mpl/H_*)^2$.\footnote{For $N$ such fields, $\mathcal{C} \sim N$ and the species scale is of order $\Mpl/\sqrt{N}$~\cite{Dvali:2007wp}. The upper bound on $\mathcal{C}$ gives $H_* \ll a_C^{-1} \ll \Mpl/\sqrt{N}$, so both the curvature scale and the inverse torus size stay below this cutoff along the contour.} Since the curvature scale along the contour is of order $H_*$, the contribution from the conformal anomaly is of order $\mathcal{C} H_*^4$ and is small compared with $V_*$ in this regime. Pure graviton loops are also subleading at large $\mathcal{C}$.

In the regime we are working in, we have $\beta \gg 1$ in \eqref{eq:casimir_beta_main}, so the CFT is at low temperature in conformal units. The vacuum energy $-\mathcal{C}$ on the unit torus fixes the leading term in the logarithm of the CFT partition function, $\log Z_{\text{CFT}} \simeq \beta \mathcal{C}$.

The Casimir energy also affects the weight through the geometry it supports. Evaluating the gravitational part of \eqref{eq:scalar_minisuperspace_action_main} on this solution, including the cosmological constant and boundary terms, gives
\begin{equation} \label{eq:casimir_gravitational_action}
    S_{\text{grav}} = -2 \Mpl^2[a^3 H]_B^K + \frac{\mathcal{C}}{3} \int_\g \di \eta \,.
\end{equation}
Both $a$ and $H$ reverse sign between the endpoints, so $a^3 H$ has the same value at both boundaries. The remaining term contributes $\Re(iS_{\text{grav}}) = \beta \mathcal{C}/3$. Combining this with the CFT partition function gives the semiclassical weight
\begin{equation}
    \left| e^{iS_{\text{grav}}} Z_{\text{CFT}} \right|
    \simeq \exp\!\left[ \frac{4}{3} \beta \mathcal{C} \right]
    = \exp\!\left[
    2 B(1/4,1/2) \left( \frac{\mathcal{C}}{3} \right)^{3/4}
    \sqrt{\frac{\Mpl}{H_*}} \right] \,.
    \label{eq:casimir_weight_main}
\end{equation}
Which features a positive exponent that is parametrically smaller than the one of the HH saddle.

\section{Discussion}\label{ref:summaryandoutlook}
In this paper, we constructed connected saddle points of the density matrix of the universe --- bra-ket wormholes --- in four-dimensional models. In particular, we considered theories with a positive cosmological constant with Hubble parameter $H_*$, and a matter field that models a fluid. We took the spatial slices to be flat tori.

The contribution to the density matrix of the wormholes we found has the form
\begin{equation}
    \varrho_{\text{WH}} \sim \exp\!\left( \mathfrak{c} \Mpl^2 H_* a_*^3 \right) \,,
    \label{eq:conclusions_wh_scaling}
\end{equation}
where $\mathfrak{c}$ is a model-dependent dimensionless coefficient and $a_*^3$ is the volume of the spatial torus at nucleation. Both the sign and the magnitude of $\mathfrak{c}$ depend on the contour in the time direction and on the microscopic realization of the fluid. While this dependence opens the door to model building of wormholes with required properties, in the future we would also like to understand it more systematically in the spirit of fluid effective field theory. At fixed real momentum, the action of the shift-symmetric torus saddles gives a classical weight whose magnitude is set by the imaginary part of the scalar displacement.

Our main goal was to find a new saddle that could change the prediction of the Hartle--Hawking one by dominating over it. The latter is constructed with $S^3$ spatial topology\footnote{By the definition we have taken here. Often the Hartle--Hawking state is more broadly identified with the no-boundary state, which has support on other compact three-manifolds including $S^1 \times S^2$ (e.g.~\cite{LaflammeThesis,Anninos:2012ft,Maldacena:2019cbz,Hertog:2024nbh,Turiaci:2025xwi}) and $T^3$ (e.g.~\cite{LaflammeThesis,LOUKO1988318,JLouko1991,Godet:2026gqw}). }, so to compare it with our toroidal solutions, we argue that when we make observations related to the early universe, we only have access to local information instead of global information. Thus, we are supposed to remain agnostic on the overall spatial topology of the universe and we should compare the magnitudes of the contributions coming from different topologies at their respective peaks. The relative weight will tell us whether the $T^3$ or the $S^3$, or other topologies are more likely. The Hartle--Hawking saddle contributes as~\cite{Hartle:1983ai}
\begin{equation}
    |\Psi_{\text{HH}}|^2 \propto \exp\!\left( \frac{8 \pi^2 \Mpl^2}{H_*^2} \right) \,.
    \label{eq:conclusions_hh_weight}
\end{equation}
We started by considering two models in which the fluid that supports the wormholes is described by a $P(X)$ theory. The first is the monomial $P(X) = X^n$ model, which realizes perfect fluids with constant speed of sound. Here we found $\mathfrak{c} < 0$, implying that these wormholes cannot dominate over HH. However, this same feature implies that the density matrix for these wormholes is normalizable. This can also be seen by deriving the same density matrix using canonical methods, as we did in Appendix~\ref{app:wdw_u_contour}. Our derivation shows that the wormholes we considered differ from those that implement the identity in the physical Hilbert space of canonical gravity \cite{Blommaert:2025bgd,Blommaert:2025rgw,Blommaert:2026jrh}. 
Other types of wormholes have been discussed recently in the literature, both in relation with reduction in the dimensionality of Hilbert spaces \cite{Usatyuk:2024mzs,Usatyuk:2024isz,Abdalla:2025gzn,Harlow:2025pvj,Abdalla:2026mxn,Zhao:2026mpl,Harlow:2026hky,Freivogel:2026tka} and with replica wormholes \cite{Hartman:2020khs, Chen:2020tes}. We focus on wormholes that are semiclassical solutions of our effective models, and it appears to be possible to find wormholes that lead to entropy islands and wormholes that compute purity of the entire spacial slice. Island calculation in our models is similar to the one presented in \cite{Hartman:2020khs} where islands were found very close to the singularity and outside of the semiclassical control. We leave investigation of entropy in our models for the future.

The second example we considered is the Dirac--Born--Infeld model, for which we also found bra-ket wormhole solutions. We chose this model to avoid the suppression of the monomial models, but given the action we landed on, it is worth asking whether such wormholes admit a UV completion in terms of D-brane instantons. Here, $\mathfrak{c} = 0$ and the Casimir contribution from other fields that we model with a CFT gives an enhancement to the density matrix of the form
\begin{align}
    \varrho \sim \exp \left( \mathfrak{c}_{\text{th}}(H_* a_*)^3 \right) \,,
\end{align}
where $\mathfrak{c}_{\text{th}}$ is an order-one constant. This wormhole can therefore dominate over the HH result for a parametrically large universe at nucleation, 
\begin{equation}
    a_* \gtrsim H_*^{-1} \left( \frac{\Mpl}{H_*} \right)^{2/3} \,.
    \label{eq:conclusions_thermal_crossing}
\end{equation}
Even though the distribution favors such large values of $a_\nuc$, the domination is subject to loop effects overcoming a classical contribution. The simplest DBI model we constructed had an unstable short-distance mode, however, it is plausible that this issue can be removed in a different version of the model.

This brings us to the most promising model we considered. Moving away from the $P(X)$ class of theories, we studied a conformally coupled scalar with a quartic potential. We showed how this theory admits a bra-ket wormhole saddle with $\mathfrak{c} > 0$ on a simple contour, making it possible to dominate the HH contribution for $a_\nuc > 1/H_*$.

In the last two cases, we obtained distributions that feature a positive exponent that favors the nucleation of a large universe. In particular, the distributions grow without bound as $a_\nuc$ increases. While this makes the density matrix non-normalizable for the volume zero mode, there can be several interpretations of such solutions. First, we may consider an infinite universe in which a zero mode does not play a role. Needless to say, computation of probabilities in such universe is challenging. Since the solution is homogeneous, it is reasonable to define all quantities per unit volume. The question is then which volume is fixed to define this normalization. In \cite{Fumagalli:2024msi} we fixed the volume at the reheating surface. Our new solutions have a preferred spacial slice which we call nucleation surface and we now propose to keep its volume fixed. Under this prescription Hubble scale at nucleation appears in the action with a positive power.

It could be that in the large-$a_\nuc$ regime some new effect becomes important and the volume is cutoff. For example, higher topologies can become important. This is a behavior that has been observed in some models, such as JT gravity~\cite{Saad:2019lba,Blommaert:2022lbh,Saad:2022kfe}, and in our setup it might stop this large-$a_\nuc$ runaway. If the cutoff volume is independent of $H_*$ most of our conclusions hold and effectively it provides the same prescription as the infinite-volume one described above. The fact that we got a large positive exponent also makes us wonder whether our wormholes could be used to set up paradoxes like the ones in \cite{Blommaert:2026jrh}, or whether they could have an interpretation in terms of static patch entropy (in this case an entropy larger than the one of the sphere saddle), and with what consequences.

Given the preference  for a large initial Hubble constant at the nucleation surface, it is also tempting to promote the constant $H_*$ to a dynamical quantity by replacing it with an inflaton potential. To construct a calculable distribution of the initial value of the inflaton field, however, we should make sure that perturbations of all dynamical fields, including the inflaton behave well in the IR. This  includes the metric tensor modes in particular. While in this paper we focused on the stability of UV modes, which is a more general feature, the answers to the previous questions are strongly model-dependent. For example, even if our monomial $P(X) = X$ model has stable UV perturbations, one can see that the IR modes have a non-normalizable contribution to the density matrix,\footnote{A long-wavelength mode with amplitude $q$ has a gradient term that contributes to the density matrix as $\exp \left( -k^2 q^2 \, \Im\int_U a \, \di t \right)$. On the $U$-contour the Gaussian grows with $q$.}. In other words, our present models do not give a well-defined power spectrum for modes that are outside of the horizon at nucleation. For this reason the full problem of inflationary initial conditions remains open. We still believe that the increase of the partition with Hubble is a novel feature that goes in the right direction. To see this consider a landscape toy model which has several metastable vacua with different values of $H_*$ but otherwise same properties. Our DBI and $\phi^4$ models then predict universe nucleation with the largest $H_*$. One can then imagine that the universe tunnels from this vacuum to start inflation. Needless to say, if the tunneling rate is slow false vacuum eternally inflates and probability comparison is very challenging. 

Our results nevertheless show that there is significant space for model building of bra-ket wormhole solutions and that they tend to evade potential no-go theorems. This motivates us to broaden the search for a model that passes all the consistency checks discussed in this paper and provide well-behaved and phenomenologically viable initial conditions  in a realistic inflationary scenario.

\subsection*{Acknowledgments}
We thank Andreas Blommaert, Yiming Chen, Barak Gabai, Victor Ivo, Juan Maldacena and Erez Urbach for fruitful discussions. We thank Joshua Kames-King for collaboration on early stages of this work. VG, OJ and MV acknowledge support from the SNF starting grant ``The Fundamental Description of the Expanding Universe''. OJ is supported in part by the Belgian Federal Science Policy Office (BELSPO) in the framework of the PRODEX Program of the European Space Agency (ESA) under contract number PEA4000144253, and by KU Leuven under grant C16/25/010 `Holography on the Horizon'. We acknowledge fruitful discussions during the workshop ``Observers, wormholes, and complex saddles in cosmology'', organized at the Bernoulli Center for Fundamental Studies (EPFL, Lausanne) from 18--22 May 2026.

\appendix
\section{\texorpdfstring{$P(X)$}{P(X)} theory on a thermal contour}\label{app:thermal_px}
In the main text, we have seen that the scalars that we use to model the fluid acquire some imaginary displacement along our bra-ket wormhole contours. In this section, we want to illustrate how this happens even in flat space if the scalar is placed on a Schwinger--Keldysh contour. Consider a homogeneous $P(X)$ scalar $\chi$ on a static $T^3$ of unit volume in flat spacetime. The action is given by \eqref{eq:px_action_general} with $a = 1$. As we did in the main text, we first compute the density matrix in the momentum basis, fixing real momenta $\pi_K$ and $\pi_B$ at the two ends. At inverse temperature $\beta > 0$, the path integral runs from bra to ket along the thermal Schwinger--Keldysh contour in Fig.~\ref{fig:thermal_px_contour},
where $t_c > 0$ is the common real part of the endpoints.

\begin{figure}[htbp]
\centering
\begin{tikzpicture}[x=1.2cm,y=.85cm,>=stealth,font=\scriptsize,
  thermalpath/.style={blue,thick,
    postaction={decorate},
    decoration={markings,mark=at position .35 with {\arrow{>}}}}]
  \planemark{(5.05,.98)}{~t}
  \draw[->] (-.8,0) -- (5.05,0);
  \draw[->] (0,-2.85) -- (0,.98);
  \coordinate (tB) at (4.2,0);
  \coordinate (tK) at (4.2,-2.3);
  \draw[thermalpath] (tB) -- (0,0);
  \draw[thermalpath] (0,0) -- (0,-2.3);
  \draw[thermalpath] (0,-2.3) -- (tK);
  \fill (0,0) circle (1pt) node[above left] {$0$};
  \fill (0,-2.3) circle (1pt);
  \fill (tB) circle (1.4pt) node[above] {$t_B=t_c$};
  \fill (tK) circle (1.4pt) node[below] {$t_K=t_c-i\beta$};
\end{tikzpicture}
\caption{Thermal Schwinger--Keldysh contour oriented from bra to ket. The two horizontal arms give opposite changes in the scalar, leaving only the displacement along the vertical leg.}
\label{fig:thermal_px_contour}
\end{figure}
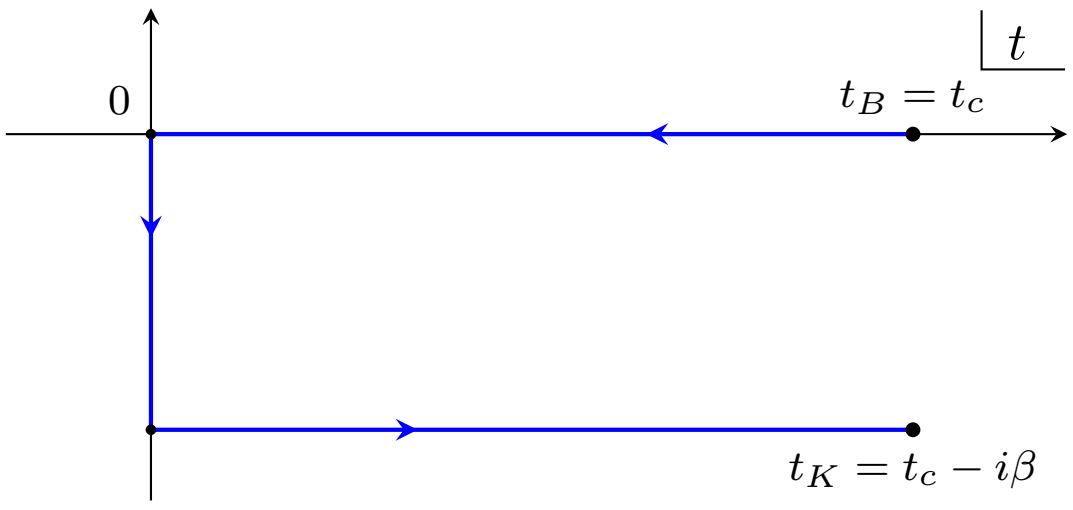

The path integral for this density matrix reads
\begin{equation}
    \varrho(\pi_K,\pi_B) = \int \mathcal{D} \chi \, e^{iS_D+i\pi_B\chi_B-i\pi_K\chi_K} \,, \quad
    S_D = \int_\g \di t \, P(\dot{\chi}^2/2) \,.
\end{equation}
Shift symmetry implies conservation of the momentum $\pi_K = \pi_B = \pi_\chi$. The boundary momentum is $\pi_\chi = P_X(v^2/2) v$ and is a function of $v = \di \chi/\di t$, the constant velocity of the scalar implied by the equations of motion\footnote{Here $v$ measures how fast the homogeneous field rolls, it is related to the sound speed as $c_s^2 = \di\log|v|/\di\log|\pi_\chi|$. For a given $P(X)$, the boundary momentum fixes both $v$ and $c_s$.}. We can proceed quite generally here, with a generic function $P(X)$ that is analytic near $X = v^2/2$, provided that $v$ is real and $\di \pi_\chi(v)/\di v \ne 0$. The conserved momentum then fixes the velocity locally, giving
\begin{equation} \label{eq:thermal_px_solution}
    \chi(t) = \chi_B + v(t - t_B) \,.
\end{equation}
The displacement along the contour is then
\begin{equation} \label{eq:thermal_px_displacement_action}
    \Delta \chi = \chi_K - \chi_B = -i \beta v \,.
\end{equation}
For the canonical scalar $P(X) = X$, it is simply $\Delta \chi = -i \beta \pi_\chi$.

The Dirichlet action is also trivially $S_D = -i \beta P(v^2/2)$. Adding the endpoint terms, one gets
\begin{equation*}
    iS_\pi = i(S_D - \pi_\chi \Delta \chi) = -\beta E \,, \quad
    E \equiv \pi_\chi v - P(v^2/2) \,.
\end{equation*}
Here $E$ is the energy of the $P(X)$ fluid, so we recover its Boltzmann weight $e^{-\beta E}$. Integrating over the constant shift of $\chi$ gives the momentum-space density matrix
\begin{equation}
    \varrho(\pi_K,\pi_B) \propto \delta(\pi_K - \pi_B) \, e^{-\beta E(\pi_K)} \,.
\end{equation}

We could also compute the flat-space density matrix with Dirichlet boundary conditions, fixing $\chi_K$ and $\chi_B$. Since the thermal interval is fixed to be $\beta$, \eqref{eq:thermal_px_displacement_action} then fixes the integration constant $v = i \Delta \chi/\beta$ and hence the momentum. The bra value $\chi_B$ fixes the additive constant in \eqref{eq:thermal_px_solution}. Together, the two field values determine the homogeneous solution on this branch.

For the FLRW wormhole with $P(X) = X^n$, the spatial volume scales with the magnitude of the charge. Indeed, $a_*^3 \propto |\pi_\chi|$ by \eqref{eq:px_aeq_charge_main}, and $a(t) \propto a_*$ by \eqref{eq:px_alpha_n}. At fixed sign, varying $|\pi_\chi|$ therefore leaves the charge density $\pi_\chi/a^3 = P_X \dot{\chi}$ and the field velocity unchanged at each $t$. Keeping $a_K = a_B = \ell$ shifts both endpoints equally along their Lorentzian branches, so the shifts cancel in $\Delta \chi$. The $U$-contour displacement \eqref{eq:px_u_periods_main} is proportional to $a_*^3/\pi_\chi$. With $\mathcal{A}_n > 0$ from \eqref{eq:px_suppression_coefficient}, it becomes
\begin{equation} \label{eq:thermal_px_flrw_comparison}
    \Delta \chi = -i \mathcal{A}_n \operatorname{sgn}(\pi_\chi) \,.
\end{equation}
A monomial wormhole on the $U$-contour can therefore connect the two field values only if they differ by $\pm i \mathcal{A}_n$. When this happens, however, the magnitude remains undetermined, and one integration constant remains unfixed.

\section{Details on the DBI model}\label{app:dbi_contour_details}
We give the explicit construction of the $U$-contour and the $U'$-contour for the DBI model discussed in \S\ref{sec:dbi_ua_main}. On each contour $a$ and $H$ have the same real values at the two boundaries and the scalar displacement vanishes, so the on-shell action is zero. The common boundary value of $\chi$ can be chosen real. We also compute the inverse temperature $\beta$ for each contour.

\paragraph{Background solution.} It will be useful to parametrize the solutions of the DBI equations of motion in terms of the dimensionless Hubble parameter $h \equiv H/H_*$, with $H_*$ defined by \eqref{eq:fluid_scales}. We also define
\begin{equation} \label{eq:dbi_delta}
    \delta \equiv 1 - \frac{2 T}{V_*} \,,
\end{equation}
so $\delta < 1$ for positive tension. The DBI scalar is characterized by the Lorentz factor $\Gamma_D = (1 - \dot{\chi}^2/T)^{-1/2}$, as in \eqref{eq:dbi_charge_main}. The Friedmann equation and momentum conservation then give
\begin{equation} \label{eq:dbi_curve_defs_main}
    \begin{aligned}
        3 \Mpl^2 H^2 &= V_* + T(\Gamma_D - 1) \\[2ex]
        a^3 \Gamma_D \dot{\chi} &= \pi_\chi
    \end{aligned}
    \quad \Longrightarrow \quad
    \begin{aligned}
        \Gamma_D(h) &= 1 + \frac{V_*}{T}(h^2 - 1) \\
        a(h) &= a_{\text{DBI}} \bigl[ (h^2 - 1)(h^2 - \delta) \bigr]^{-1/6} \,,
    \end{aligned}
\end{equation}
where $a_{\text{DBI}}^3 = \sqrt{T} \, |\pi_\chi|/V_*$. The Lorentzian expanding universe corresponds to the half-line $h > 1$, where we take the positive branch of the fractional power in $a(h)$.

The nucleation scale $a_*$ used in \S\ref{sec:dbi_ua_main} is defined by $\rho_\chi(a_*) = V_*$. Since the Friedmann equation gives $h^2 = 1 + \rho_\chi/V_*$, we have $h^2 = 2$ at equality, implying the relation
\begin{equation} \label{eq:dbi_aeq_charge_appendix}
    a_* = a_{\text{DBI}}(2 - \delta)^{-1/6} \,.
\end{equation}
With $a(h)$ and $\Gamma_D(h)$ given by \eqref{eq:dbi_curve_defs_main}, the remaining functions that we tracked in Fig.~\ref{fig:dbi_ua_main}, $t(h)$ and $\eta(h)$, follow by integration along a contour in the complex $h$ plane, as does the scalar $\chi(h)$. Indeed, momentum conservation, $H = \dot{a}/a$ and $\di \eta = \di t/a$ yield the first-order equations
\begin{equation} \label{eq:dbi_exact_curve_main}
    \begin{aligned}
        \frac{\di \chi}{\di h}
        &= -\frac{2 \sqrt{T} \, \operatorname{sgn}(\pi_\chi)}{3 H_*}
        \bigl[ (h^2 - 1)(h^2 - \delta) \bigr]^{-1/2} \,, \\
        \frac{\di t}{\di h}
        &= -\frac{1}{3 H_*} \left( \frac{1}{h^2 - 1} + \frac{1}{h^2 - \delta} \right) \,, \\
        \frac{\di \eta}{\di h}
        &= \frac{1}{a(h)} \frac{\di t}{\di h} \,.
    \end{aligned}
\end{equation}
Again, we continue fractional powers from their positive values on the real expanding branch.

\begin{figure}[htbp]
\centering
\includegraphics[width=\linewidth,trim=8pt 6pt 8pt 6pt,clip]{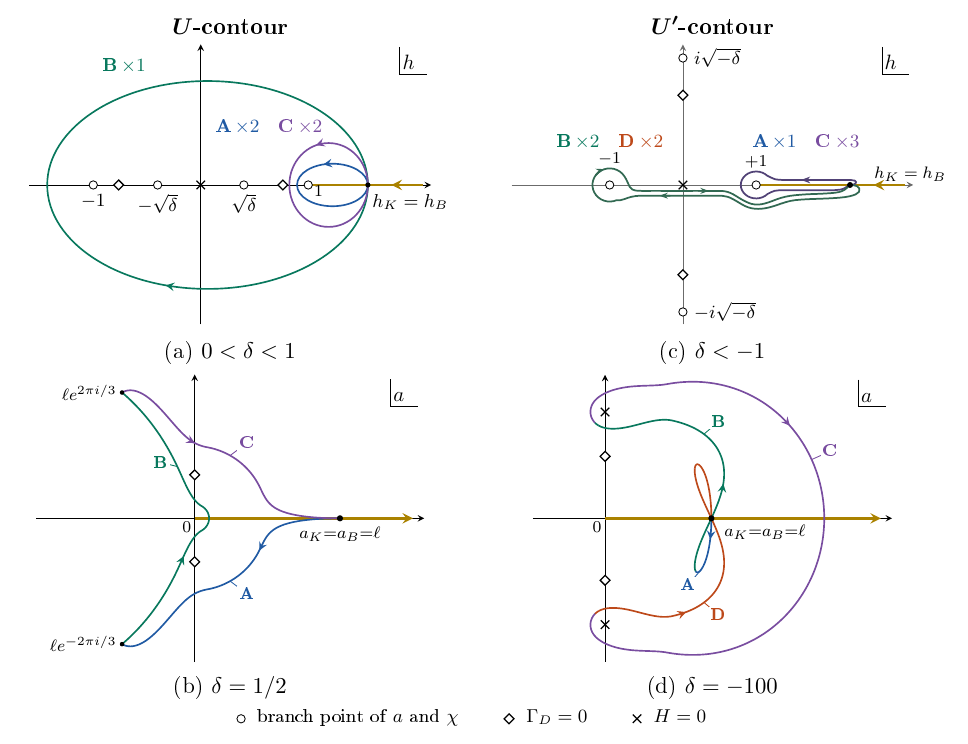}
\caption{From bra to ket, the $U$-contour in (a,b) follows $\mathrm{A} \to \mathrm{B} \to \mathrm{C}$. A and C each wind twice counterclockwise around $h = 1$, and B winds once clockwise around all four branch points. The $U'$-contour in (c,d) follows $\mathrm{A} \to \mathrm{B} \to \mathrm{C} \to \mathrm{D}$, with one, two, three and two turns, respectively. Panel (c) shows each $h$-plane loop only once. In (d), winding around the $H = 0$ turning points at $a \approx \pm i a_*$ forces the contour across the imaginary $a$ axis, where it violates the~\eqref{eq:stability_mass_test}. The bends near these points are enlarged for clarity.}
\label{fig:dbi_h_plane_circuits}
\end{figure}

\paragraph{The $U$-contour.} We now construct the complex $U$-contour introduced in \S\ref{sec:dbi_ua_main} and illustrated in Fig.~\ref{fig:dbi_ua_main}. Fig.~\ref{fig:dbi_h_plane_circuits}(a) shows its representation in the $h$ plane as three successive circuits A, B and C. For $h_K = h_B$, we first show that $a_K = a_B$ and that $\Delta \chi = 0$. We then compute the conformal period $\beta = i(\eta_K - \eta_B)$ and show that it is positive.

\begin{itemize}
\item \textbf{\boldmath$a_K = a_B$.} By \eqref{eq:dbi_curve_defs_main}, winding counterclockwise around any of the singularities $h\in\{\pm 1, \pm \sqrt{\delta}\}$ corresponds to $a$ acquiring a phase of $e^{-i\pi/3}$. Following the circuits in Fig.~\ref{fig:dbi_h_plane_circuits}(a) therefore gives the sequence shown in panel (b),
\begin{equation} \label{eq:dbi_u_scale_factor_return}
    a_B = \ell \xrightarrow{\mathrm{A}} \ell e^{-2\pi i/3} \xrightarrow{\mathrm{B}} \ell e^{2\pi i/3} \xrightarrow{\mathrm{C}} \ell = a_K \,.
\end{equation}

\item \textbf{\boldmath$\chi_K = \chi_B$.} A and C each traverse the same loop around $h = 1$ twice. The first turn changes the sign of the square root in \eqref{eq:dbi_exact_curve_main}, so the second turn cancels the displacement on the first turn,
\begin{equation*}
    \int_{\mathrm A} \di \chi = \int_{\mathrm C} \di \chi = 0 \,.
\end{equation*}

Instead, loop B encloses all four branch points and returns to its starting sheet, so we can deform it to a circle around infinity (with the connecting legs canceling as before). With $\tilde{h} = 1/h$, \eqref{eq:dbi_exact_curve_main} gives the displacement on loop B as an integral of an analytic function,
\begin{equation} \label{eq:dbi_u_scalar_return}
    \int_{\mathrm B} \di \chi
    = \oint_{\mathrm B} \frac{\di \chi}{\di h} \frac{\di h}{\di \tilde{h}} \, \di \tilde{h}
    \propto \oint_{\mathrm B}
    \bigl[ \tilde{h}^2 + O(\tilde{h}^4) \bigr]
    \bigl( -\tilde{h}^{-2} \bigr) \, \di \tilde{h}
    = 0 \,.
\end{equation}
The displacement on each of A, B and C vanishes, so $\Delta \chi = 0$. Since $a_K = a_B$ and $H_K = H_B$, the on-shell action is zero, as in \eqref{eq:dbi_ua_actions_main}.

\item
\begin{samepage}
\textbf{\boldmath$\beta > 0$.} We can evaluate the conformal period in the limit $a_K = a_B = \ell \to \infty$. On the expanding branch, this corresponds to $h_K = h_B \to 1^+$ by \eqref{eq:dbi_curve_defs_main}. Near $h = 1$, \eqref{eq:dbi_exact_curve_main} gives $\di \eta/\di h = O((h - 1)^{-5/6})$, so the arcs of A and C give zero as they shrink. On B, $\di \eta/\di h = O(h^{-4/3})$, so the outer arc gives zero as it is taken to infinity.

The legs before the arc of A and after the arc of C cancel on the original sheet, while the legs between the arcs of A and B join at $h_B$ into a passage from $1$ to $\infty$. Those between the arcs of B and C join at $h_B$ into the return passage from $\infty$ to $1$. Using the phases from \eqref{eq:dbi_u_scale_factor_return} and taking $a(h) > 0$ under the integrals gives
\begin{equation} \label{eq:dbi_ua_beta_main}
    \begin{aligned}
        \beta = i \int_U \di \eta
        &= i \left[
        e^{2\pi i/3} \int_1^\infty \frac{\di t/\di h}{a(h)} \, \di h
        + e^{-2\pi i/3} \int_\infty^1 \frac{\di t/\di h}{a(h)} \, \di h
        \right] \\
        &= \frac{1}{\sqrt{3} \, a_{\text{DBI}} H_*} \int_1^\infty
        \frac{2 h^2 - 1 - \delta}{[(h^2 - 1)(h^2 - \delta)]^{5/6}} \, \di h > 0 \,.
    \end{aligned}
\end{equation}
\end{samepage}
\end{itemize}

By analogous arguments, we find that the Weyl-anomaly contribution to CFT partition functions on this contour, proportional to $\int_U \di t \, a^3 H^4$, also vanishes, since the integrand only has square root branch points in the $h$-plane. 

\paragraph{The $U'$-contour.} As discussed in \S\ref{sec:dbi_ua_main}, the winding of $\Gamma_D$ on the $U$-contour forces a crossing with $c_s < 0$. At this crossing, a time step that damps the conformal spectators amplifies short-wavelength DBI modes and violates \eqref{eq:dbi_acoustic_condition_main}. We now construct the $U'$-contour, depicted in Fig.~\ref{fig:dbi_h_plane_circuits}, which damps both sets of modes in the UV and still gives $S_\pi = 0$.

This contour exists for $\delta < -1$ ($T > V_*$), since the singularities of $a(h)$,  $h = \pm i \sqrt{|\delta|}$, and both zeros of $\Gamma_D$ now lie on the imaginary $h$ axis, and the contour in Fig.~\ref{fig:dbi_h_plane_circuits}(c) does not wind around them. It is instead composed of four successive circuits A, B, C and D around $h = \pm1$.

\begin{itemize}
\item \textbf{\boldmath$a_K = a_B$.} As before, $a(h)$ acquires a phase of $e^{-i\pi/3}$ for every counterclockwise turn around $h = \pm1$. Since the total accumulated winding around the two singularities vanishes, we have $a_K = a_B$.

\item \textbf{\boldmath$\chi_K = \chi_B$.} Each winding around the singularities $h = \pm1$ reverses the sign of $\di \chi/\di h$ in \eqref{eq:dbi_exact_curve_main}. On each of B and D, the second turn cancels the displacement on the first turn and restores the incoming sign. Therefore
\begin{equation} \label{eq:dbi_eight_turn_scalar_return}
    \int_{\mathrm B} \di \chi = \int_{\mathrm D} \di \chi = 0 \,.
\end{equation}
As a consequence, the effect of the loops A and C is equivalent to four turns around $h = 1$, yielding
\begin{equation}
    \int_{\mathrm A} \di \chi + \int_{\mathrm C} \di \chi = 0 \quad \Longrightarrow \quad
    \Delta \chi = 0 \,.
\end{equation}
Together with $a_K = a_B$ and $H_K = H_B$, this gives $S_D = S_\pi = 0$ on $U'$.

\item \textbf{\boldmath$\beta > 0$.} As for the $U$-contour, we take $a_K = a_B = \ell \to \infty$, or $h_K = h_B \to 1^+$. Only the legs of B and D between $h = -1$ and $h = 1$ contribute to $\beta$.

We continue $1/a$ from the positive branch at the bra along the contour in Fig.~\ref{fig:dbi_h_plane_circuits}(c), picking up a factor $e^{i\pi/3}$ for each counterclockwise turn around $h = \pm1$ and $e^{-i\pi/3}$ for each clockwise turn. Including a minus sign for the legs toward $-1$ gives
\begin{equation} \label{eq:dbi_eight_turn_conformal_time}
    \int_B^K \di \eta =
    \Bigl[
    \underbrace{\bigl( -e^{i\pi/6} - i \bigr)}_{\mathrm B}
    + \underbrace{\bigl( -i + e^{-i\pi/6} \bigr)}_{\mathrm D}
    \Bigr]
    \int_{-1}^{1} \frac{1}{|a|} \frac{\di t}{\di h} \, \di h \,.
\end{equation}
The real parts cancel and the negative imaginary parts add. Since $\di t/\di h > 0$ on the interval, the conformal period is positive,
\begin{equation}
    \beta = \frac{1}{a_{\text{DBI}} H_*} \int_{-1}^{1} \frac{2 h^2 - 1 - \delta}{[(1 - h^2)(h^2 - \delta)]^{5/6}} \, \di h > 0 \,, \quad
    \delta < -1 \,.
    \label{eq:dbi_eight_turn_beta}
\end{equation}
\end{itemize}

\section{Details on the conformal model}\label{app:quartic_background}
In this appendix we give the details of the bra-ket wormhole construction of \S\ref{sec:quartic_main}, in which a conformally coupled scalar with a positive quartic potential acts as radiation on the FLRW geometry.

\paragraph{The on-shell action.} The scalar part of $S_D$, including the boundary term for the curvature coupling, reduces to the flat-space action for $\sigma$. With primes denoting derivatives with respect to $\eta$, the full on-shell Dirichlet action between the two boundary slices is
\begin{equation}
    \begin{aligned}
        S_D
        &= \int_{\eta_B}^{\eta_K} \di \eta \, \left[ -3 \Mpl^2 a'^2 + \frac{\sigma'^2}{2}
        -V_* a^4 - \frac{\lambda}{4} \sigma^4 \right] \\
        &= \int_{\eta_B}^{\eta_K} \di \eta \, \left[ \frac{\sigma'^2 - \lambda \sigma^4}{3}
        -2 \Mpl^2 a'^2 - \frac{4}{3} V_* a^4 \right] \\
        &= \int_{\eta_B}^{\eta_K} \di \eta \, \left[ \frac{1}{3}(\sigma \sigma')' - 2 \Mpl^2(aa')' \right]
        = \left[ \frac{1}{3} \sigma \sigma' - 2 \Mpl^2 aa' \right]_B^K \,.
    \end{aligned}
    \label{eq:quartic_primitive_appendix}
\end{equation}
The second line uses the Friedmann constraint \eqref{eq:quartic_friedmann_main} in the form $3 \Mpl^2 a'^2 = V_* a^4 + \rho_*$, and the last line uses $\sigma'' = -\lambda \sigma^3$ and $6 \Mpl^2 a'' = 4 V_* a^3$.

If $a$ and $H$ are equal at the endpoints, such as on the $U$-contour, we obtain \eqref{eq:quartic_actions_main} trivially upon identifying  $\pi_\sigma = \sigma'$. We can also write the momentum-basis action in integral form by using $(\sigma \sigma')' = \sigma'^2 - \lambda \sigma^4 = 2 \rho_* - 3 \lambda \sigma^4/2$,
\begin{equation}
    iS_\pi = -\frac{2 i}{3} \int_{\eta_B}^{\eta_K} \di \eta \, (\sigma \sigma')' = -\frac{4}{3} \beta \rho_* + i \lambda \int_{\eta_B}^{\eta_K} \di \eta \, \sigma^4 \,.
    \label{eq:quartic_integral_action_appendix}
\end{equation}

\paragraph{Scalar solution on the \texorpdfstring{$U$}{U}-contour.} We take the radiation $U$-contour of \S\ref{sec:generic_fluid}, shown in Fig.~\ref{fig:u_contour_fluid}(b), from bra to ket. We shift the origin of $\eta$ such that $\eta_{B,K} = \pm i \beta/2$, with $\beta = \mathcal{I}_{1/2}/(2 H_* a_*)$ given by \eqref{eq:quartic_period_main}. This ensures in particular that $a_K = a_B = \ell$.

The solution of the scalar equation in \eqref{eq:quartic_scalar_eom_main} involves the Jacobi elliptic function $\operatorname{cn}$\footnote{We use the Jacobi elliptic functions $\operatorname{sn}(\tilde{\eta} \mid m)$, $\operatorname{cn}(\tilde{\eta} \mid m)$, and $\operatorname{dn}(\tilde{\eta} \mid m)$. For their definitions see the NIST \emph{Digital Library of Mathematical Functions}, \href{https://dlmf.nist.gov/22.2.E4}{Eqs.~(22.2.4)--(22.2.6)}.}~\cite{Ivanov:2024nnd,Bars:2010zh}. In terms of the dimensionless conformal-time variable $\tilde{\eta} = (4 \lambda \rho_*)^{1/4} \eta + \theta$, the scalar solution reads
\begin{equation}
    \sigma' = -\sqrt{2 \rho_* - \lambda \sigma^4/2} \quad \Longrightarrow \quad
    \sigma(\eta) = \left( \frac{4 \rho_*}{\lambda} \right)^{1/4} \operatorname{cn}(\tilde{\eta} \mid \tfrac{1}{2}) \,.
    \label{eq:quartic_scalar_appendix}
\end{equation}
The two integration constants are $\rho_*$ and $\theta$. Differentiating with respect to $\eta$ and using $\di \, \operatorname{cn}/\di \tilde{\eta} = -\operatorname{sn} \operatorname{dn}$ gives
\begin{equation}
    \pi_\sigma(\eta) = -2 \sqrt{\rho_*} \, \operatorname{sn}(\tilde{\eta} \mid \tfrac{1}{2}) \operatorname{dn}(\tilde{\eta} \mid \tfrac{1}{2}) \,.
    \label{eq:quartic_jacobi_derivative}
\end{equation}
From now on we will suppress the $1/2$ index. The real and imaginary periods of $\operatorname{cn}(\tilde{\eta})$ are $\mathcal{I}_{1/2}$ and $i \mathcal{I}_{1/2}$, with $\mathcal{I}_{1/2}$ given by \eqref{eq:px_period_main}.

In terms of $\tilde{\eta}$, the bra and ket endpoints lie at
\begin{equation}
    \tilde{\eta}_{B,K} = \theta \pm ig \,, \quad
    g \equiv \frac{\mathcal{I}_{1/2}}{4} \left( \frac{12 \lambda \Mpl^2}{H_*^2} \right)^{1/4} \,.
    \label{eq:quartic_phase_shift_appendix}
\end{equation}
The coupling fixes the separation of the two endpoints, and $\theta$ fixes their midpoint. Fig.~\ref{fig:quartic_endpoint_reality}(b) shows that $\pi_\sigma$ is real along the vertical line $\Re\tilde{\eta} = \mathcal{I}_{1/2}/4$. One way to obtain real momenta at both endpoints is therefore to choose $\theta = \mathcal{I}_{1/2}/4 + i \epsilon$, with $\epsilon$ real. At $\epsilon = 0$, the endpoint fields are conjugate and the momenta are equal. For positive common momentum, \eqref{eq:quartic_actions_main} then gives $iS_\pi > 0$ when $\Im\sigma_K > 0$. Varying $\epsilon$ allows us to study the weight near the diagonal.

Using the quarter-period shift and imaginary-argument identities for the Jacobi elliptic functions in \eqref{eq:quartic_scalar_appendix} and \eqref{eq:quartic_jacobi_derivative},\footnote{See the NIST \emph{Digital Library of Mathematical Functions}, Tables~\href{https://dlmf.nist.gov/22.4.T3}{22.4.3} and~\href{https://dlmf.nist.gov/22.6.T1}{22.6.1}.} we obtain the endpoint values for any real $\epsilon$,
\begin{equation}
    \begin{aligned}
        \sigma_{B,K}
        &= \mp i \left( \frac{\rho_*}{\lambda} \right)^{1/4}
        \frac{\operatorname{sn}(g \pm \epsilon)}{\operatorname{dn}(g \pm \epsilon)} \,, \\
        \pi_{B,K}
        &= -\sqrt{2 \rho_*} \,
        \frac{\operatorname{cn}(g \pm \epsilon)}{\operatorname{dn}^2(g \pm \epsilon)} \,.
    \end{aligned}
    \label{eq:quartic_jacobi_endpoint_appendix}
\end{equation}

\begin{figure}[tbp]
 \centering
 \includegraphics[width=.9\linewidth]{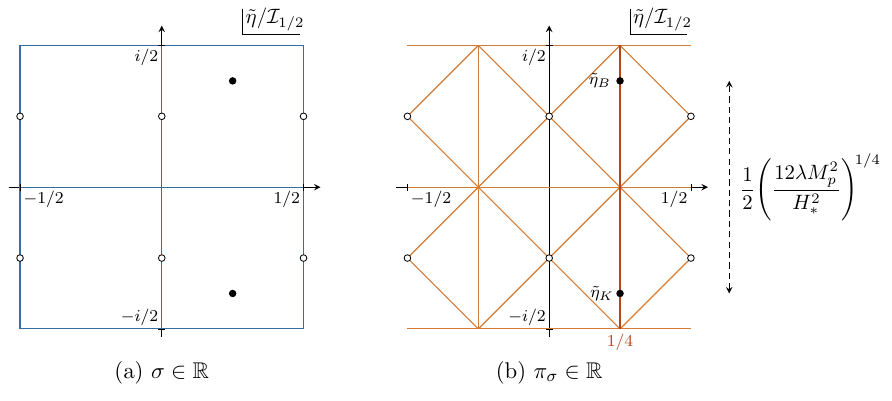}
\caption{Lines in the $\tilde{\eta}/\mathcal{I}_{1/2}$ plane on which $\sigma$ is real (blue, left) or $\pi_\sigma$ is real (orange, right). Open circles mark poles. The endpoints lie on the thick orange line for $\Re\theta = \mathcal{I}_{1/2}/4$. The dashed arrow gives their separation $2 g/\mathcal{I}_{1/2}$ in these units, from \eqref{eq:quartic_phase_shift_appendix}.}
 \label{fig:quartic_endpoint_reality}
\end{figure}

Moreover, substituting the endpoint data \eqref{eq:quartic_jacobi_endpoint_appendix} at $\epsilon = 0$ into the boundary action and eliminating $\rho_*$ using \eqref{eq:quartic_scalar_eom_main}, we obtain the diagonal action \eqref{eq:quartic_enhanced_actions_main},
\begin{equation}
    \left. iS_\pi \right|_{\epsilon=0} = \mathfrak{c}(g) \, \Mpl^2 H_* a_*^3 \,, \quad
    \mathfrak{c}(g) = -\frac{2 \mathcal{I}_{1/2}}{g} \frac{\operatorname{sn}(g) \operatorname{cn}(g)}{\operatorname{dn}^3(g)} \,.
    \label{eq:quartic_diagonal_action_generic_appendix}
\end{equation}
The coupling therefore determines the sign of the coefficient of the nucleation volume. The first interval of enhancement is $\mathcal{I}_{1/2}/4 < g < \mathcal{I}_{1/2}/2$, corresponding to $1/12 < \lambda \Mpl^2/H_*^2 < 4/3$. To obtain the weight near the diagonal in this interval, we vary $\epsilon$ at fixed $\ell$ and fixed momentum sum $\pi_K + \pi_B$, using \eqref{eq:quartic_jacobi_endpoint_appendix} to determine $\rho_*$. This gives
\begin{equation}
    \begin{aligned}
        iS_\pi = {} &
        \frac{(2/\lambda)^{1/4} \operatorname{sn}(g)}
        {3 \sqrt{-\operatorname{cn}(g)}}(\pi_K + \pi_B)^{3/2} \\
        & \quad \times \biggl( 1
        -\frac{3 \operatorname{cn}^2(g)}{2 \operatorname{sn}^4(g)}
        \left( \frac{\pi_K - \pi_B}{\pi_K + \pi_B} \right)^2
        + \order{\frac{(\pi_K - \pi_B)^4}{(\pi_K + \pi_B)^4}} \biggr) \,.
    \end{aligned}
    \label{eq:quartic_momentum_action_appendix}
\end{equation}
The weight grows with the common momentum along the diagonal and decreases when the momenta separate at fixed sum.

\section{Including spatial curvature}\label{sec:sphere_wormhole}
We illustrate the effects of curvature on Bra-ket wormholes by consider a canonical massless scalar $\chi$ on round $S^3$ spatial slices. At small scalar momentum, curvature dominates over matter at the outer turning point and the wormhole approaches two Hartle--Hawking caps joined by a narrow throat. We fix the conserved momentum $\pi_\chi = \text{vol}_\Sigma \, a^3 \dot{\chi}$, where $\text{vol}_\Sigma = 2 \pi^2$ is the volume of the unit three-sphere. For compact $\chi$, this momentum is the quantized axion charge of the de Sitter wormhole studied in~\cite{Aguilar-Gutierrez:2023ril}. The Friedmann equation for the squared scale factor $x \equiv a^2$ reads
\begin{equation} \label{eq:friedmann_sphere}
    \frac{\dot{x}^2}{4 x^2} = \frac{\mathcal{Q}(x)}{x^3} \,, \quad
    \mathcal{Q}(x) = H_*^2(x^3 + a_*^6) - x^2 \,, \quad
    a_*^3 = \frac{|\pi_\chi|}{\sqrt{6} \Mpl H_* \text{vol}_\Sigma} \,.
\end{equation}
Here $a_*$ is defined at fluid--vacuum equality, as for the flat solution in \eqref{eq:integration_constants_wigner}. The Euclidean continuation of \eqref{eq:friedmann_sphere} gives the scale-factor equation for the axion--de Sitter solution~\cite{Myers:1988sp,Gutperle:2002km}. We first consider $H_* a_* \ll 1$, so the scalar term in the Friedmann equation is subleading to the curvature term at the Hubble scale $a \sim H_*^{-1}$. The cubic $\mathcal{Q}(x)$ therefore has three real roots with $x_1 < 0 < x_2 \ll x_3$. The scalar energy balances curvature at the throat of radius $\sqrt{x_2}$, giving $x_2 \simeq H_* a_*^3$. At $\sqrt{x_3} \simeq H_*^{-1}$, curvature balances the vacuum energy and the caps join the expanding Lorentzian branches shown in Fig.~\ref{fig:sphere_geometry}(a). As $\pi_\chi \to 0$ the throat pinches off, leaving one cap for the ket and one for the bra.

\begin{figure}[htbp]
\centering
\definecolor{nucleationViolet}{HTML}{685783}
\definecolor{nucleationTeal}{HTML}{197574}
\definecolor{lorentzian}{RGB}{170,130,0}
\begin{tabular}{@{}c@{\hspace{.5cm}}c@{}}
\begin{tikzpicture}[
    baseline=0pt,line cap=round,line join=round,
    sphere outline/.style={line width=.65pt},
    sphere rim/.style={line width=.47pt},
    sphere hidden rim/.style={sphere rim,dash pattern=on 1.3pt off 1.2pt},
    sphere guide/.style={draw=black!62,line width=.42pt},
    sphere label/.style={font=\small,inner sep=1.4pt},
    sphere branch label/.style={sphere label,text=nucleationTeal!80!black}
]
\def\sphereJoin{1.65}
\def\sphereEnd{3.30}
\def\sphereCap{.67}
\def\sphereNeckRatio{.125}
\def\sphereFlare{.32}
\pgfmathdeclarefunction{sphereSliceRadius}{1}{%
  \pgfmathparse{abs(#1) <= \sphereJoin
    ? \sphereCap*sqrt(\sphereNeckRatio^2+(1-\sphereNeckRatio^2)*sin(90*(#1)/\sphereJoin)^2)
    : \sphereCap*(1+\sphereFlare*((abs(#1)-\sphereJoin)/(\sphereEnd-\sphereJoin))^2)}%
}
\pgfmathdeclarefunction{sphereSliceSlope}{1}{%
  \pgfmathparse{abs(#1) <= \sphereJoin
    ? \sphereCap^2*(1-\sphereNeckRatio^2)*pi/(2*\sphereJoin)
       *sin(90*(#1)/\sphereJoin)*cos(90*(#1)/\sphereJoin)/sphereSliceRadius(#1)
    : 2*\sphereCap*\sphereFlare*(abs(#1)-\sphereJoin)*sign(#1)/(\sphereEnd-\sphereJoin)^2}%
}
\pgfmathdeclarefunction{sphereRimProjection}{1}{%
  \pgfmathparse{tan(18)*sphereSliceSlope(#1)}%
}
\newcommand{\sphereTubeSegment}[4]{%
  \pgfmathsetmacro{\leftangle}{acos(sphereRimProjection(#1))}
  \pgfmathsetmacro{\rightangle}{acos(sphereRimProjection(#2))}
  \fill[#3]
    plot[domain=#1:#2,samples=65,variable=\u]
      (\u,{sphereSliceRadius(\u)*sphereRimProjection(\u)},
          {sphereSliceRadius(\u)*sqrt(1-sphereRimProjection(\u)^2)})
    -- plot[domain=\rightangle:-\rightangle,samples=34,variable=\ang]
      (#2,{sphereSliceRadius(#2)*cos(\ang)},{sphereSliceRadius(#2)*sin(\ang)})
    -- plot[domain=#2:#1,samples=65,variable=\u]
      (\u,{sphereSliceRadius(\u)*sphereRimProjection(\u)},
          {-sphereSliceRadius(\u)*sqrt(1-sphereRimProjection(\u)^2)})
    -- plot[domain=-\leftangle:\leftangle,samples=34,variable=\ang]
      (#1,{sphereSliceRadius(#1)*cos(\ang)},{sphereSliceRadius(#1)*sin(\ang)}) -- cycle;
  \foreach \side in {-1,1}{
    \draw[sphere outline,#4] plot[domain=#1:#2,samples=65,variable=\u]
      (\u,{sphereSliceRadius(\u)*sphereRimProjection(\u)},
          {\side*sphereSliceRadius(\u)*sqrt(1-sphereRimProjection(\u)^2)});
  }
}
\newcommand{\sphereSliceRim}[2]{%
  \pgfmathsetmacro{\sliceangle}{acos(sphereRimProjection(#1))}
  \pgfmathsetmacro{\backangle}{360-\sliceangle}
  \draw[sphere hidden rim,#2] plot[domain=\sliceangle:\backangle,samples=36,variable=\ang]
    (#1,{sphereSliceRadius(#1)*cos(\ang)},{sphereSliceRadius(#1)*sin(\ang)});
  \draw[sphere rim,#2] plot[domain=-\sliceangle:\sliceangle,samples=36,variable=\ang]
    (#1,{sphereSliceRadius(#1)*cos(\ang)},{sphereSliceRadius(#1)*sin(\ang)});
}

\begin{scope}[x={(0.95106cm,0cm)},y={(-0.30902cm,0cm)},z={(0cm,1cm)}]
  \sphereTubeSegment{-\sphereEnd}{-\sphereJoin}{nucleationTeal!19}{nucleationTeal}
  \sphereTubeSegment{-\sphereJoin}{\sphereJoin}{nucleationViolet!15}{nucleationViolet}
  \sphereTubeSegment{\sphereJoin}{\sphereEnd}{nucleationTeal!8}{nucleationTeal}
  \foreach \slice in {-\sphereEnd,-\sphereJoin,\sphereJoin}{
    \sphereSliceRim{\slice}{nucleationTeal}
  }
  \sphereSliceRim{0}{nucleationViolet}
  \filldraw[fill=nucleationTeal!8,sphere rim,draw=nucleationTeal]
    plot[domain=0:360,samples=75,variable=\ang]
      (\sphereEnd,{sphereSliceRadius(\sphereEnd)*cos(\ang)},
                  {sphereSliceRadius(\sphereEnd)*sin(\ang)}) -- cycle;
\end{scope}

\pgfmathsetmacro{\joinprojection}{cos(18)*\sphereJoin}
\pgfmathsetmacro{\outerprojection}{cos(18)*\sphereEnd+sin(18)*sphereSliceRadius(\sphereEnd)}
\node[sphere branch label,anchor=east] at ({-\outerprojection-.18},0) {$a_B=\ell$};
\node[sphere branch label,anchor=west] at ({\outerprojection+.18},0) {$a_K=\ell$};
\node[sphere label] at (0,1.29) {Throat size $\sqrt{x_2}$};
\draw[sphere guide] (0,1.01) -- (0,{sphereSliceRadius(0)+.025});
\draw[sphere guide] (\joinprojection,-\sphereCap) -- (\joinprojection,-.91);
\node[sphere label,anchor=north] at (\joinprojection,-.93) {Cap size $\sqrt{x_3}$};
\end{tikzpicture}
&
\begin{tikzpicture}[
    baseline=0pt,scale=.80,>=stealth,font=\footnotesize,
    singularity/.style={circle,draw=black,fill=black,inner sep=0pt,minimum size=3pt},
    turning point/.style={cross out,draw=black,semithick,inner sep=0pt,minimum size=3.5pt},
    sphere contour/.style={blue,thick,postaction={decorate},
        decoration={markings,mark=at position .22 with {\arrow{>}},
                             mark=at position .78 with {\arrow{>}}}}
]
    \path[use as bounding box] (-2.15,-1.75) rectangle (4.08,1.85);
    \planemark{(4.02,1.79)}{\,x}
    \draw[->] (-2.12,0) -- (4.0,0);
    \draw[->] (0,-1.68) -- (0,1.80);
    \draw[red,dashed,thick] (-2.12,0) -- (-.68,0);
    \draw[lorentzian,very thick,postaction={decorate},
        decoration={markings,mark=at position .77 with {\arrow{>}}}] (0,0) -- (.82,0);
    \draw[lorentzian,very thick,->] (2.10,0) -- (4.0,0);
    \draw[red,dashed,thick] (.82,0) -- (2.10,0);
    \draw[sphere contour] (3.28,0)
        .. controls (2.70,-.04) and (2.50,-1.00) .. (1.52,-1.00)
        .. controls (.72,-1.00) and (.31,-.66) .. (.31,0)
        .. controls (.31,.66) and (.72,1.00) .. (1.52,1.00)
        .. controls (2.50,1.00) and (2.70,.04) .. (3.28,0);
    \node[turning point,label=below:$x_1$] at (-.68,0) {};
    \node[turning point,label=above:$x_2$] at (.82,0) {};
    \node[turning point,label=above:$x_3$] at (2.10,0) {};
    \node[singularity,label=above left:$0$] at (0,0) {};
    \fill (3.28,0) circle (1.3pt) node[above right] {$\ell^2$};
\end{tikzpicture}
\\
{\small (a)} & {\small (b)}
\end{tabular}
\caption{The $S^3$ bra-ket wormhole for $H_* a_* \ll 1$. (a)~The throat at $x = x_2$ joins two Euclidean caps (violet). Each meets an expanding Lorentzian branch (teal) at $x = x_3$. (b)~The blue contour runs clockwise from bra to ket in the $x$ plane, with $x_K = x_B = \ell^2$. Gold arrows indicate Lorentzian expansion and red dashes show the cuts of $\sqrt{\mathcal{Q}}$. Crosses mark the turning points $H = 0$.}
\label{fig:sphere_geometry}
\end{figure}
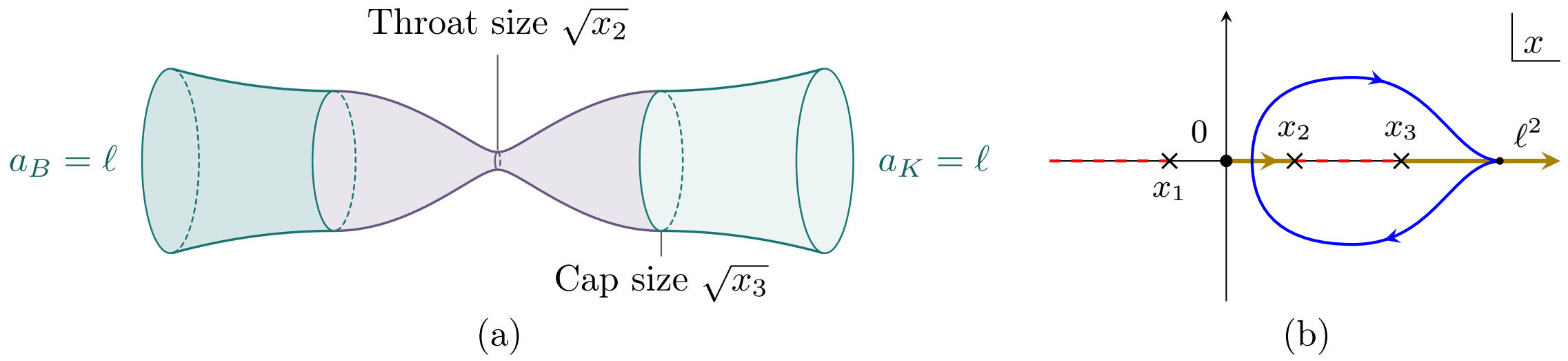

The contour in Fig.~\ref{fig:sphere_geometry}(b) starts and ends at $x = \ell^2 > x_3$ on the expanding branch. In the $x$ plane it winds clockwise around $x_2$ and $x_3$, leaving the origin outside. The Lorentzian legs in Fig.~\ref{fig:sphere_geometry}(a) cancel because the contour traverses the same real interval in opposite directions.

We go from $x_3$ to $x_2$ just below the cut with $\sqrt{\mathcal{Q}} = -i \sqrt{-\mathcal{Q}}$ and return above it with the opposite sign. The Euclidean scale factor thus completes one full oscillation.

Spatial curvature adds a bulk term to the on-shell Dirichlet action \eqref{eq:onshell_bulk_scalar_main}. The Legendre transform \eqref{eq:momentum_action_def} then gives the fixed-momentum action
\begin{equation}
    S_\pi = -2 \Mpl^2 \text{vol}_\Sigma[a^3 H]_B^K -\pi_\chi \Delta \chi + 2 \Mpl^2 \text{vol}_\Sigma \int_\g a \, \di t \,.
\end{equation}
The first term vanishes because $a$ and $H$ are equal at the endpoints. The scalar displacement $\Delta \chi = (\pi_\chi/\text{vol}_\Sigma) \int_\g \di t/a^3$ is purely imaginary, as on the torus. Using $\di t = \sqrt{x} \, \di x/(2 \sqrt{\mathcal{Q}(x)})$ on the two sides of the cut and the momentum relation in \eqref{eq:friedmann_sphere}, we obtain the exponent of the diagonal momentum entry of the density matrix,
\begin{equation} \label{eq:sphere_integrals}
    \begin{aligned}
        iS_\pi
        &= 2 \Mpl^2 \text{vol}_\Sigma \int_{x_2}^{x_3}
        \frac{x - 3 H_*^2 a_*^6/x}{\sqrt{-\mathcal{Q}(x)}} \, \di x \\
        &= 6 \Mpl^2 \text{vol}_\Sigma \int_{x_2}^{x_3}
        \frac{\sqrt{-\mathcal{Q}(x)}}{x} \, \di x \,.
    \end{aligned}
\end{equation}
In the second line we dropped a total derivative of $\sqrt{-\mathcal{Q}}$, whose boundary contribution vanishes at the turning points.

In the conformal frame, a spectator CFT evolves on the static cylinder with unit $S^3$ spatial sections. The imaginary conformal-time interval gives its inverse temperature \eqref{eq:conformal_inverse_temperature},
\begin{equation} \label{eq:sphere_period}
    \beta = i(\eta_K - \eta_B) = i \int_\g \frac{\di t}{a} = \int_{x_2}^{x_3} \frac{\di x}{\sqrt{-\mathcal{Q}(x)}} > 0 \,.
\end{equation}

For $H_* a_* \ll 1$, splitting the period integral at an intermediate $x$ with $x_2 \ll x \ll x_3$ gives $\log(2 x/x_2) + \log(4 x_3/x)$ to leading order. The first momentum correction to the action comes from the throat, where $-\mathcal{Q}(x) \simeq x^2 - x_2^2$. We find
\begin{align}
    \beta &\simeq 3 \log\frac{2}{H_* a_*} \gg 1 \,,
    \label{eq:beta_sphere}
    \\*
    iS_\pi &\simeq \frac{8 \pi^2 \Mpl^2}{H_*^2}
    -\frac{\sqrt{6} \pi}{2} \Mpl|\pi_\chi| \,.
    \label{eq:wigner_action_sphere}
\end{align}
The linear momentum correction agrees with the four-dimensional result in Eq.~(28) of \cite{Ivo:2026ijv}. As the momentum vanishes, we recover the Hartle--Hawking weight $|\Psi_{\text{HH}}|^2$ of \eqref{eq:conclusions_hh_weight}~\cite{Hartle:1983ai}. The weight of our four-dimensional saddle decreases with $|\pi_\chi|$, in agreement with~\cite{Aguilar-Gutierrez:2023ril} (This should be contrasted with the three-dimensional case considered in~\cite{Blommaert:2026jrh}, where an almost Lorentzian lapse contour selects a dominant saddle whose action is independent of the scalar momentum). Therefore, the preferred $S^3$ configuration is thus pure Hartle--Hawking. Moreover, as $\pi_\chi \to 0$, $\beta \to \infty$ and the conformal probes are prepared in their vacuum at zero temperature.

At $(H_* a_*)^6 = 4/27$ the turning points merge at $x_2 = x_3 = 2/(3 H_*^2)$. On the shrinking interval, $-\mathcal{Q}(x) \simeq (x - x_2)(x_3 - x)$, and \eqref{eq:sphere_integrals} and \eqref{eq:sphere_period} give
\begin{equation} \label{eq:sphere_merger}
    \beta \longrightarrow \pi \,, \quad
    iS_\pi \longrightarrow 0 \,.
\end{equation}
The corresponding Euclidean action and proper-time period are given in~\cite{Ivo:2026ijv}. For larger $|\pi_\chi|$, the same contour encloses a complex conjugate pair. As $H_* a_* \to \infty$, curvature becomes negligible and $x_{2,3}/a_*^2 \to e^{\pm i\pi/3}$. The leading conformal period and momentum suppression then reduce to the flat stiff-fluid results \eqref{eq:px_u_periods_main} and \eqref{eq:wigner_function_u_main}.

\section{Details of stability criteria}

\subsection{Probe criteria and KSW}\label{app:probe_ksw}
We now compare the probe criterion of \S\ref{sec:probe_stability} with the Kontsevich--Segal--Witten (KSW) criterion~\cite{Kontsevich:2021dmb,Witten:2021nzp}. For a probe CFT, a real, positive inverse temperature $\beta = i \int_\gamma \di t/a$ ensures thermal damping between the endpoints. If we require high-energy states to be damped on every step $\di t$ from bra to ket, we obtain the conformal probe criterion, $\Im(\di \eta) = \Im(\di t/a) < 0$. For a conformally coupled scalar $\chi$, we took the rescaled field $\sigma = a \chi$ to be real along the contour. For a positive mass term to damp on the same step, we also need $\Im(a^2 \di \eta) = \Im(a \, \di t) < 0$. Together, these inequalities give the \eqref{eq:conformal_test} and \eqref{eq:stability_mass_test}.

Now take $\chi$ to be a minimally coupled scalar of constant mass $m > 0$ and keep $\chi$ itself real. The reality prescriptions for $\chi$ and $\sigma$ agree at the Lorentzian boundaries, where $a$ is real, and differ when $a$ becomes complex. On a homogeneous FLRW background, the action for $\chi$ is
\begin{equation}
    S_\chi = \frac{1}{2} \int_\gamma \di t \int \di^3 \bmx \, a^3 \left[ \left( \frac{\partial \chi}{\partial t} \right)^2 -\frac{(\nabla \chi)^2}{a^2} - m^2 \chi^2 \right] \,.
\end{equation}
We take the path integral over real $\chi$ with weight $e^{iS_\chi} = e^{-S_{E,\chi}}$ and ask whether it converges along our contour. At fixed spatial position, the field increment $\di \chi$ along the contour is real. On a step $\di t$, the coefficients of $(\di \chi)^2$ and $(\nabla \chi)^2$ in $-iS_\chi = S_{E,\chi}$ are $-ia^3/(2 \, \di t)$ and $ia \, \di t/2$, respectively. Both have positive real parts when
\begin{equation}
    \Im\!\left( \frac{\di t}{a^3} \right) < 0 \,, \quad
    \Im(a \, \di t) < 0 \,.
    \label{eq:stability_unrotated_coefficients}
\end{equation}
We call this the kinetic FLRW criterion. For the mass term to damp as well, we need $\Im(a^3 \di t) < 0$. On the branch continued from the real boundary data, these three conditions together are equivalent to the full KSW criterion for our four-dimensional isotropic metric,
\begin{equation}
    |\operatorname{Arg}[-(\di t)^2]| + 3|\operatorname{Arg}(a^2)| < \pi \,.
    \label{eq:stability_ksw}
\end{equation}
Here $\operatorname{Arg}$ denotes the principal argument of each metric eigenvalue.

For a given phase of $a$, each criterion restricts the direction of the contour in the complex $t$ plane. Write $\varphi = \arg a$ and $\theta = \arg(\di t) + \pi/2$, so that $\theta = 0$ corresponds to a step along the negative imaginary $t$ axis. Following the phases continuously from the Lorentzian boundaries gives
\begin{equation}
    \begin{aligned}
        \text{Conformal probe, real } \sigma: \quad
        &|\theta - \varphi| < \frac{\pi}{2} \,, \\
        \text{CFT plus mass, real } \sigma: \quad
        &|\theta| + |\varphi| < \frac{\pi}{2} \,, \\
        \text{Kinetic FLRW, real } \chi: \quad
        &|\theta - \varphi| + 2|\varphi| < \frac{\pi}{2} \,, \\
        \text{Full KSW:} \quad
        &|\theta| + 3|\varphi| < \frac{\pi}{2} \,.
    \end{aligned}
    \label{eq:stability_phase_cones}
\end{equation}

At $\varphi = \pi/3$, for example, KSW excludes every tangent direction, yet the rescaled probe still admits directions along which both its kinetic and mass terms damp. Fig.~\ref{fig:stability_mass_conditions} shows one such direction.

\begin{figure}[htbp]
 \centering
 \includegraphics[width=0.9\linewidth]{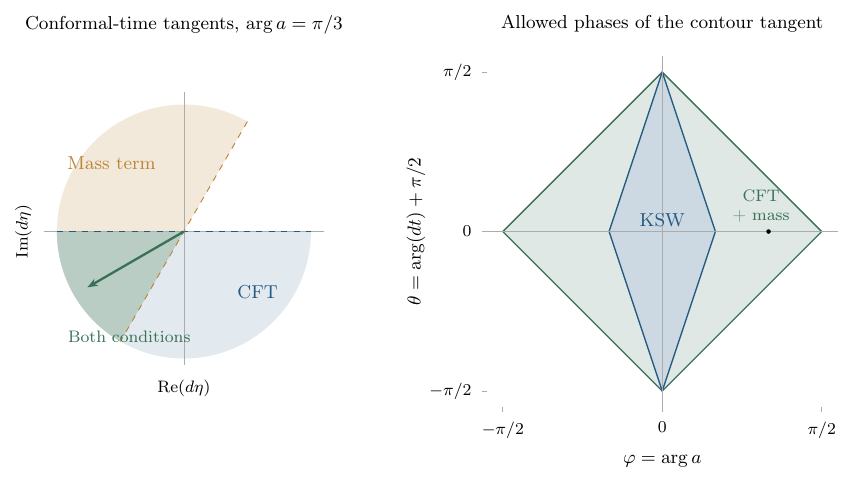}
\caption{Pointwise damping for a conformal probe with a positive mass term. The left panel shows the allowed directions of $\di \eta$ at $\arg a = \pi/3$. The CFT requires $\Im(\di \eta) < 0$ (blue), and the mass term requires $\Im(a^2 \di \eta) < 0$ (amber). The arrow at $\arg(\di \eta) = -5 \pi/6$ satisfies both conditions even though $\Re(a^2) < 0$. The right panel compares the CFT plus mass region (green) with the KSW region (blue) in \eqref{eq:stability_phase_cones}. The black point represents the tangent on the left. On each boundary, at least one damping coefficient has vanishing real part.}
 \label{fig:stability_mass_conditions}
\end{figure}

Table~\ref{tab:probe_ksw_models} compares the four criteria for the torus wormholes in the main text. For a constant-$w$ fluid, the $U$-contour admits a representative satisfying the CFT plus mass criterion precisely when $w > -1/3$. The kinetic FLRW criterion requires $w > 1/3$, and the mass term of the minimally coupled scalar raises the bound to $w > 1$. KSW therefore excludes every fluid $U$-contour in our range $-1/3 < w \leq 1$, including the stiff fluid/axion.

For these fluid wormholes on $T^3$, the obstruction may be related to the fact that the scale factor provides a good clock in the region allowed by KSW. Within this region, $|\arg a| < \pi/6$ and $\Im(\di t) < 0$ from bra to ket. In this wedge, the Friedmann equation \eqref{eq:friedmann_fluid} gives an expanding branch $H(a)$ that is analytic and nonzero. Since $\di t = \di a/[aH(a)]$, any contour that stays in the wedge and returns to the same $a$ has $t_K - t_B = 0$ and $\beta = i \oint \di a/[a^2 H(a)] = 0$. A contour returning to the same size must therefore leave the wedge to reach a different imaginary time or acquire a nonzero $\beta$.

\begin{table}
 \centering\small
 \setlength{\tabcolsep}{4pt}
 \renewcommand{\arraystretch}{1.2}
 \begin{tabular}{@{}p{0.40\linewidth}>{\centering\arraybackslash}p{0.09\linewidth}
     *{2}{>{\centering\arraybackslash}p{0.13\linewidth}}>{\centering\arraybackslash}p{0.17\linewidth}@{}}
 \toprule
 Model and contour & KSW & Kinetic FLRW & Conformal probe & CFT plus mass\\
 \midrule
 Fluid $U$, $-1/3<w<1/3$ (including dust)
   & No & No & Yes & Yes\\
 Radiation $U$, $w=1/3$
   & No & Marginal & Yes & Yes\\
 Fluid $U$, $1/3<w\leq1$ (including the stiff fluid)
   & No & Yes & Yes & Yes\\
 Conformal quartic $U$, \S\ref{sec:quartic_main}
   & No & Marginal & Yes & Yes$^{\dagger}$\\
 DBI $U$, $0<\delta<1$
   & No & No & Yes & No\\
 DBI $U'$, $\delta=-100$
   & No & No & Yes & No\\
 Casimir wormhole
   & No & No & Yes & No\\
 \bottomrule
 \end{tabular}
\caption{This table summarizes which of our models satisfy the criteria on probe fields. ``Yes'' means that the criterion is satisfied. For a marginal case, the real parts of both kinetic coefficients are nonnegative, and at least one vanishes at an interior point. The kinetic FLRW criterion keeps $\chi$ real. The conformal probe criterion keeps $\sigma = a \chi$ real and requires $\Im(\di t/a) < 0$. The last column also requires $\Im(a \, \di t) < 0$ on the same contour. $^{\dagger}$For the quartic model the positive-mass condition follows from the radiation contour \eqref{eq:mass_sinh_analytic_contour} with $0 < r < 1$. The entries for $U'$ refer to the representative in Fig.~\ref{fig:dbi_h_plane_circuits}(d).}
 \label{tab:probe_ksw_models}
\end{table}

The conformally coupled quartic model has the same geometry as radiation. Its $U$-contour is therefore also marginal for the kinetic FLRW criterion and fails KSW. The enhanced quartic saddle nevertheless admits a contour that damps a conformal probe with a positive mass term.

The DBI $U$-contour, the $U'$-contour shown in Fig.~\ref{fig:dbi_h_plane_circuits}(d), and the Casimir wormhole all cross the imaginary $a$ axis. For $a$ to reach this axis, its phase must leave both the range $|\varphi| < \pi/4$ allowed by the kinetic FLRW criterion and the narrower range $|\varphi| < \pi/6$ allowed by KSW. For the rescaled probe, the obstruction comes from the mass term. At the crossing, $a^2 < 0$, so a step with $\Im(\di \eta) < 0$ has $\Im(a^2 \di \eta) > 0$. The positive mass term then amplifies fluctuations along that step.

\subsection{Four-dimensional uplift of the de Sitter JT bra-ket wormholes}\label{app:jt_uplift}
Every torus wormhole in Table~\ref{tab:probe_ksw_models} admits a contour that damps a massless conformal probe. We now want to show that this criterion, albeit weaker than either the full KSW criterion or the kinetic FLRW criterion, rules out some of the possible models and contours that one can consider. As an example, we consider the uplift of the de Sitter JT bra-ket wormholes that were constructed in \cite{Fumagalli:2024msi} and show that the uplift violates this criterion. The uplift can be obtained by considering spatial slices with topology $S^1\times S^2$. Consider the Schwarzschild--de Sitter solution whose near-extremal throat gives de Sitter JT gravity~\cite{Maldacena:2019cbz}. The metric is
\begin{equation}
    H_*^2 \di s^2 = -\frac{\di t^2}{f(t)} + f(t) \, \di \omega^2 + t^2 \di \Omega_2^2 \,, \quad
    f(t) = t^2 - 1 + \frac{\mu}{t} \,.
    \label{eq:jt_uplift_metric}
\end{equation}
Here $t$ is the time coordinate in Hubble units, $\omega$ the coordinate along the $S^1$ circle, and $\mu$ a dimensionless mass parameter. For $0 < \mu < \mu_c$, where $\mu_c = 2/(3 \sqrt{3})$ is the extremal value, $f$ has a negative root $t_3$ and two positive roots, the black-hole horizon $t_-$ and the cosmological horizon $t_+ > t_-$. For real $t > t_+$, this metric describes an expanding cosmology whose spatial slices have topology $S^1\times S^2$. We therefore consider the bra and ket lying at the same exterior time $t_K = t_B > t_+$. The contour inherited from JT winds around $t_+$ alone.

Can this contour damp fluctuations both around the circle and along the sphere? To make contact with JT, we choose the conformal frame in which the $S^1$ circle has constant circumference, even though we allow for Weyl rescalings. In terms of its conformal time $\eta$, the rescaled metric is
\[
    \di \eta = \frac{\di t}{f(t)} \,, \quad
    \di \hat{s}^2 = \frac{H_*^2}{f(t)} \, \di s^2 = -\di \eta^2 + \di \omega^2 + q(t) \, \di \Omega_2^2 \,, \quad
    q(t) = \frac{t^2}{f(t)} \,.
\]
The $(\eta,\omega)$ metric is that of a flat cylinder, with light rays along $\di \omega = \pm \di \eta$. In JT, the matter trace identifies the two ends of this cylinder, and the nonzero Euclidean conformal-time period supplies the second cycle of the flat torus~\cite{Fumagalli:2024msi}. In the uplift, $q(t)$ measures how the sphere changes size relative to the circle.

Write $\sigma$ for the massless, conformally coupled scalar of \eqref{eq:stability_mass_covariant} in this frame, and take it to be real along the contour $\gamma$ from bra to ket. The derivative terms in $S_E = -iS_\sigma$ are
\begin{equation}
    S_{E,\text{der}} = \frac{i}{2} \int_\gamma \di \eta \int \di \omega \, \di \Omega_2
    \left[
    q(t) \bigl( -(\partial_\eta \sigma)^2 + (\partial_\omega \sigma)^2 \bigr)
    + (\nabla_{S^2} \sigma)^2
    \right] \,,
    \label{eq:jt_uplift_probe_action}
\end{equation}
where the angular gradient is taken on the unit sphere. The curvature coupling contains no derivatives of $\sigma$, so these terms govern short-wavelength fluctuations. For $e^{-S_E}$ to damp fluctuations for all infinitesimal $d\eta$ along the contour, its quadratic term in $S_E$ must have a positive real part.

Compare the two spatial gradients in \eqref{eq:jt_uplift_probe_action}. The ratio of the circle coefficient to the sphere coefficient is $q(t)$. Choosing a different conformal frame can change which field configurations are real on the complex contour. However, a nonsingular Weyl rescaling multiplies all three derivative coefficients by the same factor, so their relative phases are the same in every frame. Between the two horizons, $q(t) < 0$, so a contour step that damps a variation around the circle amplifies a variation along the sphere, even if we apply a Weyl rescaling to the metric. The dashed contour in Fig.~\ref{fig:jt_uplift_contours}(a) crosses this interval, as must any contour winding around $t_+$ alone. This contour therefore violates the conformal criterion, implying that UV fluctuations are not damped along this contour and that backreaction can become important and modify the bra-ket wormhole solution that one could find on this contour.

Could a contour around both horizons avoid this obstruction? We must avoid every point in the complex $t$ plane where the two spatial coefficients have opposite phases. To trace these points, we write the negative real values of $q$ in terms of a parameter $0 < u < 1$,
\[
    q = -\frac{u}{1 - u} \quad
    \Longleftrightarrow \quad
    t^3 - ut + \mu u = 0 \,.
\]
As $u$ decreases from one to zero, all three roots approach the origin. The root from $t_3$ stays real, while the two from the horizons meet at $t = 3 \mu/2$ before following conjugate arcs. The red curves in Fig.~\ref{fig:jt_uplift_contours}(a) thus join all three zeros of $f$. A closed contour avoiding these curves must then wind around all three singularities, so its conformal-time period vanishes,
\begin{equation}
    \beta = i(\eta_K - \eta_B) = i \oint_\gamma \frac{\di t}{f(t)} = 0 \,.
    \label{eq:jt_uplift_zero_period}
\end{equation}
To return to $\eta_B$, the contour must therefore have $\Im(\di \eta) > 0$ somewhere, as in Fig.~\ref{fig:jt_uplift_contours}(b). There must be a point where $\di \eta$ is real, and the derivative and the $S^1$ gradient in \eqref{eq:jt_uplift_probe_action} then have opposite coefficients. The contour therefore fails the conformal criterion even if one allows for different Weyl rescalings.

\begin{figure}[htbp]
 \centering
 \includegraphics[width=0.84\linewidth]{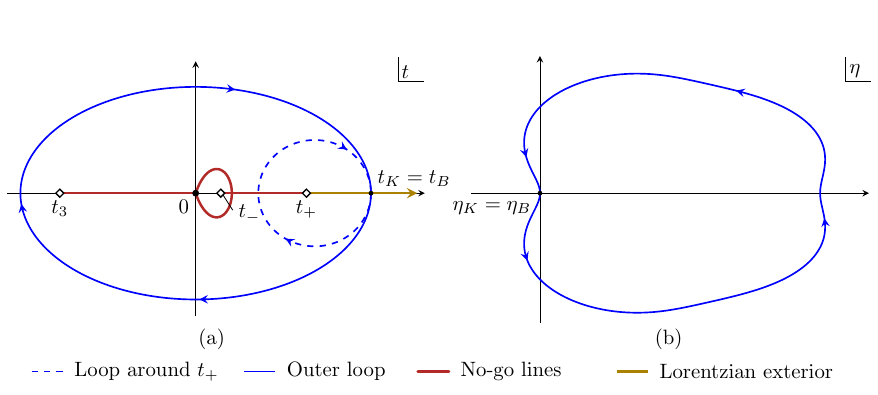}
\caption{Bra-ket contours for $\mu = \mu_c/2$. In the complex $t$ plane (a), the dashed contour encloses $t_+$, and the solid contour encloses all three zeros of $f$ (diamonds). The red curves mark $t^2/f(t) < 0$, and the dot marks the singularity at $t = 0$. Panel (b) shows the solid contour in the complex $\eta$ plane.}
 \label{fig:jt_uplift_contours}
\end{figure}

\section{Bra-ket wormholes in the canonical description}\label{app:wdw_u_contour}
For the noncompact scalar with $P(X) = X$, the path integral on the $U$-contour gives a density matrix that is diagonal in scalar momentum and suppresses large $|\pi_\chi|$ exponentially, as in \eqref{eq:wigner_function_u_main}. Here we ask how this density matrix can be derived in the canonical description. The main point we want to show is that the bra-ket wormholes we constructed are different from the ones that implement the identity in the physical Hilbert space in the canonical quantization of gravity, discussed in \cite{Blommaert:2025bgd,Blommaert:2025rgw,Blommaert:2026jrh}.

The Wheeler--DeWitt equation gives an expanding wave function for each conserved scalar momentum. We follow its WKB phase from bra to ket. At equal boundary size, the phases on the two Lorentzian legs cancel, leaving the contour around the complex turning points to determine the weight of each mode.

On the unit torus, the momenta following from \eqref{eq:scalar_minisuperspace_action_main} are $p_a = -6 \Mpl^2 a^2 H$ and $\pi_\chi = a^3 \dot{\chi}$. With Laplace--Beltrami ordering, the Hamiltonian constraint becomes the Wheeler--DeWitt equation \cite{DeWitt:1967yk}
\begin{equation}
    \left[ (a \partial_a)^2 - 6 \Mpl^2 \partial_\chi^2 + 36 \Mpl^4 H_*^2 a^6 \right] \psi(a,\chi) = 0 \,.
    \label{eq:wdwu_constraint}
\end{equation}
Shift symmetry lets us label the solutions by the scalar momentum $k$. At leading WKB order, the expanding mode is $\psi_k^{\text{WdW}}(a,\chi) \simeq \exp[ik \chi + iW_k(a)]$, with
\begin{equation}
    W'_k(a) = p_a(a,k) = -\frac{6 \Mpl^2 H_*}{a} \sqrt{a^6 + a_*^6} \,, \quad
    a_*^3(k) = \frac{|k|}{\sqrt{6} \Mpl H_*} \,.
    \label{eq:wdwu_mode}
\end{equation}
Before we extremize over $k$, the phase from bra to ket is $k \Delta \chi + \int_{a_B}^{a_K} p_a \, \di a$, with the scalar displacement $\Delta \chi$ defined in \eqref{eq:onshell_boundary_main}.

We now have to choose which contour in $a$ to use to determine the density matrix in the field basis. We take the $U$-contour of \S\ref{sec:canonical_limit} for $P(X) = X$, shown in Fig.~\ref{fig:wdwu_contour}(a). We will see that this gives exactly the same density matrix \eqref{eq:wigner_function_u_main} that we have computed in the main text but gives a different perspective on how to obtain it.

Choose a common point $a_0$ on the two Lorentzian legs and set $W_k(a_0) = 0$. Cutting the contour at this point, as in Fig.~\ref{fig:wdwu_contour}(a), gives
\begin{equation}
    \int_{a_B}^{a_K} p_a \, \di a
    = \underbrace{\int_{a_B}^{a_0} p_a \, \di a}_{-W_k(a_B)}
    + \underbrace{\oint_{U} p_a \, \di a}_{S_{\text{throat}}(k)}
    + \underbrace{\int_{a_0}^{a_K} p_a \, \di a}_{W_k(a_K)} \,.
    \label{eq:wdwu_split}
\end{equation}
When we include the scalar phases, the contribution of this contour in the field basis is
\begin{equation}
    \varrho_U(a_K,\chi_K;a_B,\chi_B) \simeq \int\frac{\di k}{2 \pi} \, \psi_k^{\text{WdW}}(a_K,\chi_K) \, e^{iS_{\text{throat}}(k)} \, \psi_k^{\text{WdW} \, *}(a_B,\chi_B) \,.
    \label{eq:wdwu_factorization}
\end{equation}
The conjugate WdW wave function is defined on real arguments, giving the scalar phase $e^{ik\Delta \chi}$ of \eqref{eq:rho_field_basis}. The result \eqref{eq:wdwu_factorization} should be contrasted with the recent proposal that the no-boundary density matrix of the universe is the identity on the physical Hilbert space \cite{Blommaert:2025bgd,Blommaert:2025rgw}, at least when an observer is included. In the canonical description, this identity is obtained by group averaging over the Lorentzian lapse. In our model, the corresponding semiclassical expression would be the integral over Wheeler--DeWitt modes in \eqref{eq:wdwu_factorization} with unit weight for each mode.\footnote{For the Wheeler--DeWitt states, their inner products and Lorentzian wormhole amplitudes in this model, see~\cite{Gorbenko:TaddeiVarrone}.} Instead, the $U$-contour assigns the mode of scalar momentum $k$ the weight $e^{iS_{\text{throat}}(k)}$. The comparison therefore depends on the momentum dependence of the throat action.

We now compute the throat action and show that by employing a saddle point we get the same result we obtained using the action \eqref{eq:wigner_function_u_main}. To compute the throat action on the same sheet as the time contour, put $z = 3 H_* t$ and $x = (a/a_*)^3 = -\sinh z$. The root $Y = \sqrt{1 + x^2}$ continues as $Y = -\cosh z$ from the upper endpoint $z = 3 H_* t_c + i \pi$. In the variable $u = x + Y = -e^z$,
\begin{equation}
    p_a \, \di a = -2 \Mpl^2 H_* a_*^3 \, Y \frac{\di x}{x} \,, \quad
    Y \frac{\di x}{x} = \di Y + \frac{\di u}{u - 1} - \frac{\di u}{u + 1} \,.
    \label{eq:wdwu_period_form}
\end{equation}
Along the throat loop in Fig.~\ref{fig:wdwu_contour}(b), the phase of $u$ decreases by $2 \pi$. The contour starts at $u > 1$ and crosses the negative real axis between $-1$ and $0$, since it passes to the left of $t = 0$. It therefore encloses the pole at $u = 1$ clockwise and leaves $u = -1$ outside. The integral of $\di Y$ vanishes, giving
\begin{equation}
    S_{\text{throat}}(k) = 4 \pi i \Mpl^2 H_* a_*^3 = i \mathcal{A}_1|k| \,, \quad
    \mathcal{A}_1 = 2 \pi \sqrt{\frac{2}{3}} \, \Mpl \,.
    \label{eq:wdwu_throat}
\end{equation}

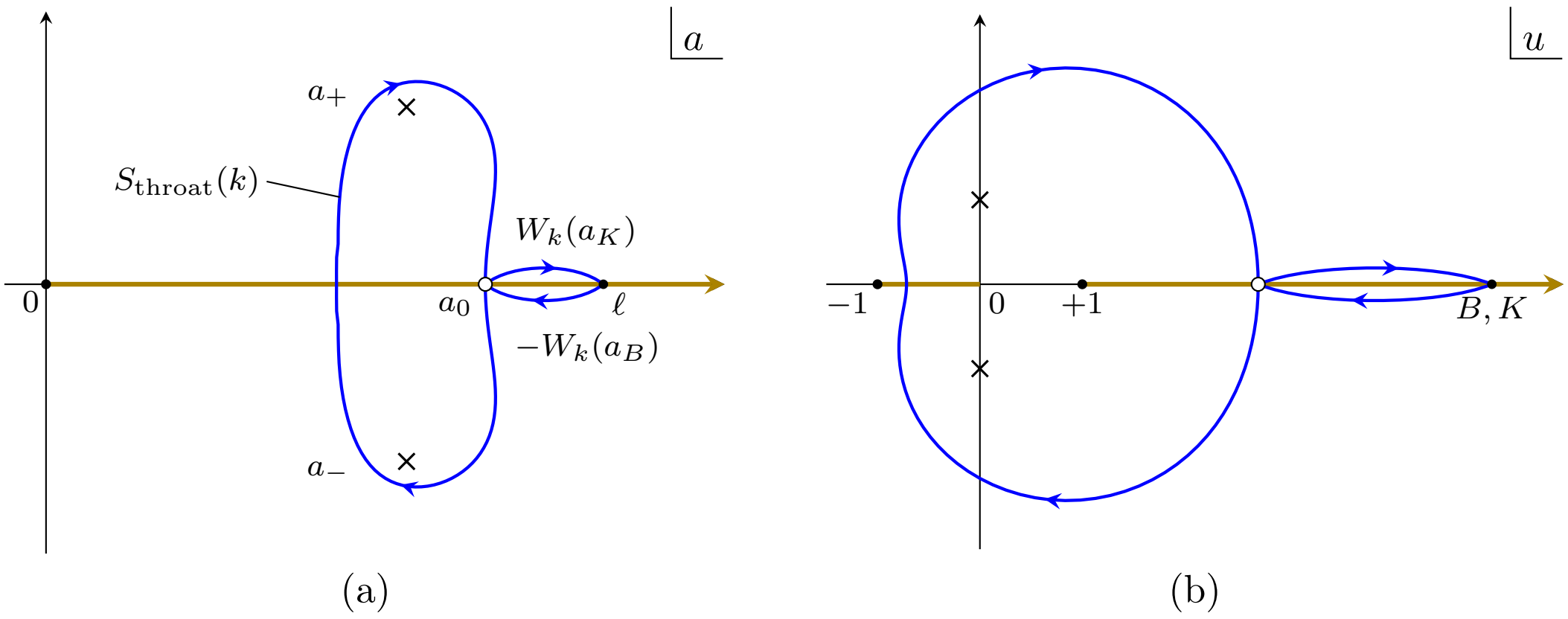
\begin{figure}[htbp]
\centering
\definecolor{wdwlorentzian}{RGB}{170,130,0}
\begin{tikzpicture}[>=stealth,font=\scriptsize,
  branch/.style={wdwlorentzian,very thick},
  contour/.style={blue,thick},
  flow/.style={postaction={decorate},decoration={markings,
    mark=at position .27 with {\arrow{>}},
    mark=at position .73 with {\arrow{>}}}},
  leg/.style={contour,postaction={decorate},decoration={markings,
    mark=at position .60 with {\arrow{>}}}},
  turn/.style={cross out,draw=black,semithick,inner sep=0pt,minimum size=3.5pt},
  match/.style={circle,draw=black,fill=white,inner sep=0pt,minimum size=3.4pt},
  declare function={
    wdwB(\t)=5/6-(2/3)*cos(\t)-.5*cos(\t)^2;
    wdwXR(\t)=-sinh(wdwB(\t))*cos(\t);
    wdwXI(\t)=-cosh(wdwB(\t))*sin(\t);
    wdwArg(\t)=atan2(wdwXI(\t),wdwXR(\t))/3;
    wdwRad(\t)=(wdwXR(\t)^2+wdwXI(\t)^2)^(1/6);
  }]

\pgfmathsetmacro{\wdwas}{sinh(1)^(1/3)}
\pgfmathsetmacro{\wdwal}{sinh(ln(5))^(1/3)}
\pgfmathsetmacro{\wdwus}{exp(1)}
\newcommand{\wdwlegs}[2]{%
  \draw[leg] (#2,0) .. controls ([yshift=-5.5pt]$(#1,0)!.77!(#2,0)$)
                         and ([yshift=-5.5pt]$(#1,0)!.23!(#2,0)$) .. (#1,0);
  \draw[leg] (#1,0) .. controls ([yshift=5.5pt]$(#1,0)!.23!(#2,0)$)
                         and ([yshift=5.5pt]$(#1,0)!.77!(#2,0)$) .. (#2,0);}

\begin{scope}[x=3.70cm,y=3.15cm]
  \draw[->] (-.10,0) -- (1.63,0);
  \draw[->] (0,-.76) -- (0,.77);
  \draw[branch,->] (0,0) -- (1.63,0);
  \fill (0,0) circle (1.25pt) node[below left,inner sep=1.5pt] {$0$};
  \draw[contour,flow] plot[domain=180:-180,samples=121,variable=\t]
    ({wdwRad(\t)*cos(wdwArg(\t))},{wdwRad(\t)*sin(wdwArg(\t))});
  \node[turn] at ({sqrt(3)/2}, .5) {};
  \node[turn] at ({sqrt(3)/2},-.5) {};
  \node[left,inner sep=2pt] at (.75,.53) {$a_+$};
  \node[left,inner sep=2pt] at (.75,-.53) {$a_-$};
  \node[anchor=east,inner sep=1.5pt] (throataction) at (.53,.29)
    {$S_{\rm throat}(k)$};
  \draw[thin] (throataction.east) --
    ({wdwRad(-20)*cos(wdwArg(-20))},{wdwRad(-20)*sin(wdwArg(-20))});
  \wdwlegs{\wdwas}{\wdwal}
  \node[match,label={[inner sep=1.7pt]below left:$a_0$}] at (\wdwas,0) {};
  \fill (\wdwal,0) circle (1.2pt) node[below right,inner sep=2pt] {$\ell$};
  \node[above right,inner sep=1.5pt] at ({\wdwas+.055},.085) {$W_k(a_K)$};
  \node[below right,inner sep=1.5pt] at ({\wdwas+.055},-.115) {$-W_k(a_B)$};
\end{scope}
\begin{scope}[shift={(8.30,0)},x=.91cm,y=.75cm]
  \draw[->] (-1.50,0) -- (5.7,0);
  \draw[->] (0,-3.14) -- (0,3.20);
  \draw[branch] (-1,0) -- (0,0);
  \draw[branch,->] (1,0) -- (5.70,0);
  \draw[contour,flow] plot[domain=180:-180,samples=121,variable=\t]
    ({-exp(wdwB(\t))*cos(\t)},{-exp(wdwB(\t))*sin(\t)});
  \foreach \s in {-1,1}{\node[turn] at (0,\s) {};}
  \fill (-1,0) circle (1.25pt) node[below left,inner sep=2pt] {$-1$};
  \fill (1,0) circle (1.25pt) node[below,inner sep=2pt] {$+1$};
  \node[below right,inner sep=2pt] at (0,0) {$0$};
  \wdwlegs{\wdwus}{5}
  \node[match] at (\wdwus,0) {};
  \fill (5,0) circle (1.2pt) node[below,inner sep=3pt] {$B,K$};
\end{scope}
\planemark{(6.03,2.48)}{\,a}
\planemark{(13.49,2.48)}{\,u}
\node[font=\small] at (2.84,-2.74) {(a)};
\node[font=\small] at (10.21,-2.74) {(b)};
\end{tikzpicture}
\caption{The three contributions to the WKB action in \eqref{eq:wdwu_split}. From the bra at $a_B = \ell$, the lower arrow runs to the common matching point $a_0$ (open circle), giving $-W_k(a_B)$. The clockwise loop around the turning points $a_\pm$ (crosses) gives $S_{\text{throat}}(k)$. The upper arrow returns to the ket at $a_K = \ell$, giving $W_k(a_K)$. The two exterior legs are drawn slightly apart where they retrace the real Lorentzian branch (gold). In the $u$ plane, the same throat loop encloses the logarithmic pole at $+1$ and leaves $-1$ outside. Notice that this is exactly the same contour that we have used for the calculation of the density matrix using the saddle point of the path integral.}
\label{fig:wdwu_contour}
\end{figure}

At $a_K = a_B = \ell$, the Lorentzian phases cancel. Notice that we got a real, negative $iS_{\text{throat}}(k)$, so that the full integral over $k$ converges. To pass to the momentum basis, integrate over both scalar endpoints with the Fourier phase $\pi_B \chi_B - \pi_K \chi_K$ of \eqref{eq:momentum_action_def}. In terms of the mean field $\bar{\chi} = (\chi_K + \chi_B)/2$ and momentum $\bar{\pi} = (\pi_K + \pi_B)/2$, the full phase is
\begin{equation}
    (\pi_B - \pi_K) \bar{\chi} + (k - \bar{\pi}) \Delta \chi + S_{\text{throat}}(k) \,.
    \label{eq:wdwu_fourier}
\end{equation}
Integration over the mean field gives $\delta(\pi_K - \pi_B)$. At the joint saddle, variation of $\Delta \chi$ fixes $k = \bar{\pi}$. The Fourier integral over $\Delta \chi$ enforces this condition exactly. Variation of $k$ gives $\Delta \chi = -S'_{\text{throat}}(k) = -i \mathcal{A}_1 \operatorname{sgn} k$, the scalar displacement in \eqref{eq:integration_constants_wigner}. The throat weight at $k = \pi_K = \pi_B$ therefore gives
\begin{equation} \label{eq:wdw_u_density_matrix}
    \varrho_U(\pi_K,\pi_B;\ell) \propto \delta(\pi_K - \pi_B) \exp\!\left[ -2 \pi \sqrt{\frac{2}{3}} \, \Mpl|\pi_K| \right] \,,
\end{equation}
in agreement with \eqref{eq:wigner_function_u_main}.
\endgroup

\bibliography{main}
\bibliographystyle{utphys.bst}
\end{document}